\documentclass[aps,prl,reprint,amsmath,amssymb,superscriptaddress,longbibliography,floatfix,nofootinbib]{revtex4-2}
\usepackage[T1]{fontenc}
\usepackage{lmodern}
\usepackage{bm,mathtools,mathrsfs,graphicx,booktabs}
\usepackage{pgf,import}
\usepackage{tikz}
\usetikzlibrary{decorations.pathreplacing}
\usepackage[strings]{underscore}

\usepackage[colorlinks=true]{hyperref}
\usepackage{xcolor}
\definecolor{referencegray}{gray}{0.40}
\usepackage{microtype}
\hypersetup{linkcolor=referencegray,citecolor=referencegray,urlcolor=referencegray,
 pdftitle={Stiefel--Whitney Parents of Anomalous Floquet Phases},pdfauthor={Volker Karle}}
\newcommand{\ii}{\mathrm{i}}
\newcommand{\id}{\mathbf{1}}

\newcommand{\Tr}{\operatorname{Tr}}
\newcommand{\tr}{\operatorname{tr}}
\newcommand{\sgn}{\operatorname{sgn}}

\newcommand{\diag}{\operatorname{diag}}

\newcommand{\ket}[1]{\lvert #1\rangle}
\newcommand{\bra}[1]{\langle #1\rvert}
\begin{document}
\title{Stiefel--Whitney Parents of Anomalous Floquet Phases}
\author{Volker Karle}
\email{vkarle@issp.u-tokyo.ac.jp}
\affiliation{Institute for Solid State Physics, University of Tokyo, Kashiwa 277-8581, Japan}
\affiliation{Institute of Science and Technology Austria, Am Campus 1, 3400 Klosterneuburg, Austria}
\date{\today} 
\let\origaddcontentsline\addcontentsline
\renewcommand{\addcontentsline}[3]{}
\begin{abstract}
Anomalous Floquet phases host chiral edge modes in every quasienergy gap despite vanishing band Chern numbers, and the gap closings that separate them from trivial phases are generically accidental and occur one gap at a time. We show that they can descend from a gapless parent of the stroboscopic operator, the cyclic Floquet metal, in which these closings are enforced: its second Stiefel--Whitney number forces an odd number of Dirac cones between every pair of neighboring quasienergy bands, for any number of bands, a configuration forbidden in static band structures by the fermion doubling theorem. A suitable mass term that breaks the protecting symmetry gaps all cones together and, depending on its sign, turns the metal into a trivial or an anomalous Floquet insulator. The Stiefel--Whitney number also fixes the parity of the accompanying jumps in the quantized Floquet magnetization and axion coupling. We construct explicit drives, including a nearest-neighbor kagome protocol for three bands.
\end{abstract}
\maketitle

\textit{Introduction.---}Controlling a system out of equilibrium offers a way to engineer its wavefunctions, topology, and responses~\cite{Oka2009,Lindner2011,OkaKitamura2019}, and periodic driving even gives rise to topological phases with no static counterpart~\cite{Kitagawa2010,Rudner2013,RoyHarper2017}. Among these, anomalous Floquet phases host chiral edge modes in every quasienergy gap despite vanishing band Chern numbers~\cite{Kitagawa2010,Rudner2013}, have been observed in photonic, microwave, acoustic, and cold-atom platforms~\cite{Maczewsky2017,Hu2015,Peng2016,Mukherjee2017,Wintersperger2020}, and show a quantized Floquet magnetization and Chern--Simons axion coupling in the bulk~\cite{PeraltaGavensky2025,PeraltaGavensky2026}. Their topology is characterized by one winding number per gap of the time evolution over a period, which counts the chiral edge modes of that gap~\cite{Rudner2013}. The micromotion within the period is not essential, however, since the same drive applied to a semi-infinite sample $x\geq0$ with an edge gives a stroboscopic half-space operator $\widehat U$, whose index, the net transport along the edge, equals the windings~\cite{Graf2018,Tauber2018}. The bulk stroboscopic operator $U=U(T)$ fixes only the differences of the windings, the band Chern numbers, and the common integer is a chiral edge flow, a quantum anomaly that no finite-time evolution of a local one-dimensional Hamiltonian can generate~\cite{GNVW2012}. Reaching an anomalous phase from a trivial one therefore requires changing the winding of every gap while all band Chern numbers stay zero. A winding, however, changes only where the bulk operator closes its gap, by $\pm1$ per simple cone~\cite{Nathan2015,Gomi2020,Unal2019,Wintersperger2020}. Such closings are generically accidental and occur one gap at a time, through intermediate Chern phases, so that no single parameter controls this transition.

In static systems, symmetry-protected gapless parents provide such control: the Dirac cones of graphene, protected by $C_{2z}T$ symmetry, which makes the Bloch states real, are gapped by a uniform Semenoff mass into a trivial insulator and by Haldane's mass, which has opposite signs at the two cones, into a Chern insulator~\cite{Semenoff1984,Haldane1988}. In multiband systems, the same reality condition assigns Stiefel--Whitney and Euler charges to such nodes~\cite{Ahn2019,AhnReview2019,Wu2019,Bouhon2020,Dai2021,Karle2023}, which symmetry breaking and driving convert into Chern, anomalous Euler, and Dirac-string phases~\cite{BouhonEuler2022,Slager2024,Karle2026}. A parent that closes every gap at once needs an odd number of cones in each gap. Static real band structures forbid this, since their lowest and highest bands have only one neighbor each, so that the number of cones between neighboring bands is even, a variant of the fermion doubling theorem~\cite{NielsenNinomiya1981a,NielsenNinomiya1981b}. Quasienergy has no lowest or highest band, which allows unpaired touchings in driven systems~\cite{Leykam2016,Bomantara2016}, and Bessho and Sato showed that a bulk invariant of chiral Floquet operators enforces cones in two different gaps, which for two bands are all gaps~\cite{BesshoSato2021}.

\begin{figure}[!t]
\centering
\import{figures/}{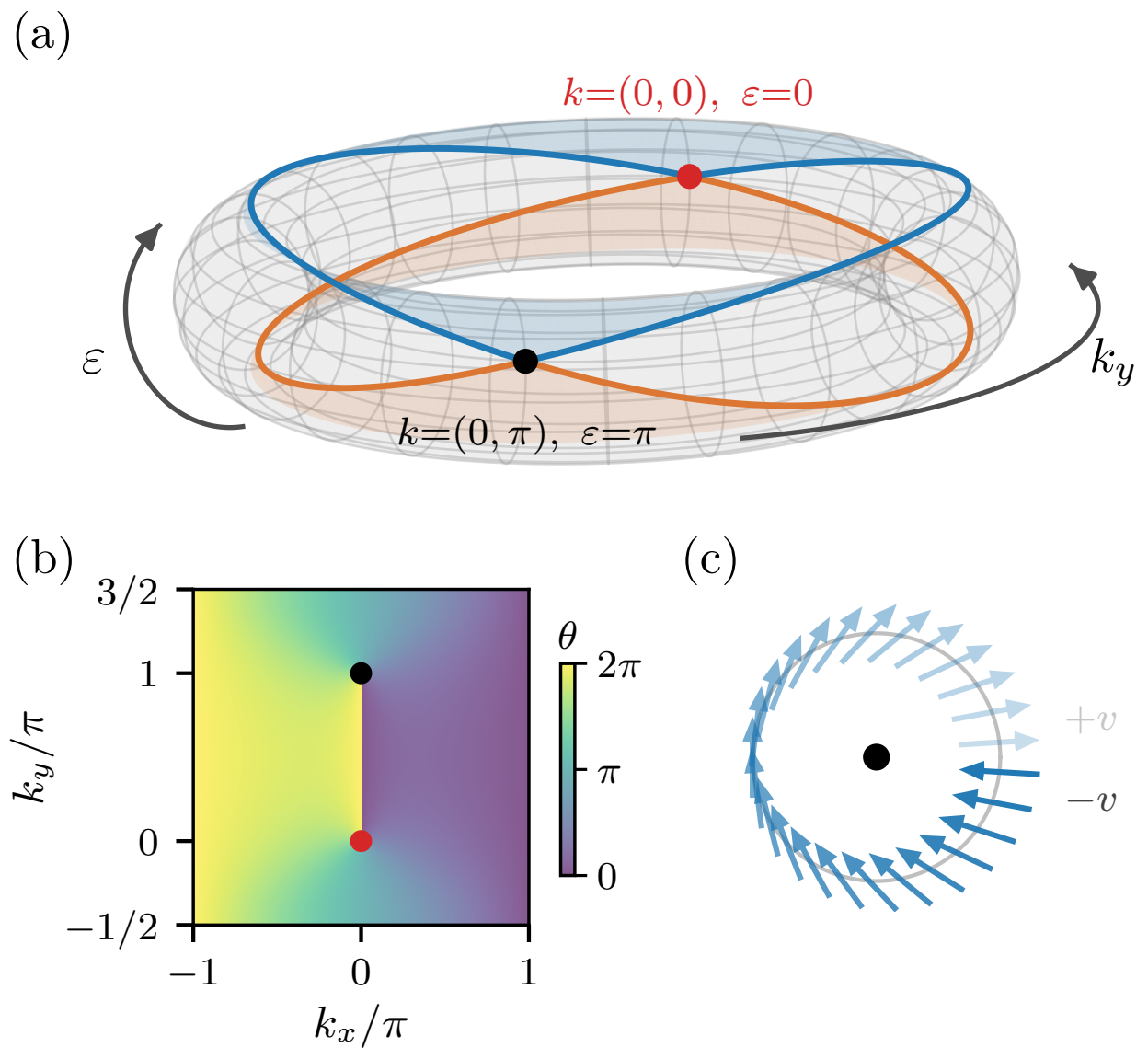}
\caption{\textbf{Two-band cyclic Floquet metal.} (a) Quasienergy spectrum over momentum $k_y$ and quasienergy $\varepsilon$ for all $k_x$ (shaded), with the cut $k_x=0$ in bold. The two bands form a closed ring and touch at one Dirac cone in each gap, at $\varepsilon=0$ (red) and $\varepsilon=\pi$ (black). (b) Angle $\theta=\arg(d_1+\ii d_2)$ (color) that fixes the real eigenvectors $(\cos\frac\theta2,\sin\frac\theta2)$ of Eq.~\eqref{eq:mainseed}; it winds once around each cone. The eigenvectors change sign across the Dirac strings, visible as jumps of the color, one connecting the two cones and one along $k_x=\pm\pi$. (c) A real eigenvector $v$ transported around a cone returns as $-v$. All panels use $\alpha=1$ and $m=0$.}
\label{fig:parent_schematic}
\end{figure}

In this Letter, we construct the missing parent of anomalous Floquet phases, the \emph{cyclic Floquet metal}, a gapless stroboscopic operator in which a symmetry that makes the eigenstates real enforces an odd number of Dirac cones in every quasienergy gap, for any number of bands. For local lattice unitaries in two dimensions with such a symmetry, for example the $C_{2z}T$ symmetry of graphene, we prove that the parity of the number of Dirac cones between every pair of neighboring quasienergy bands equals a $\mathbb Z_2$ invariant, the second Stiefel--Whitney number $\nu_{\rm SW}$ of their real (Takagi) bundle (Fig.~\ref{fig:parent_schematic}). A uniform mass that breaks the symmetry gaps all cones together and turns the metal into a trivial insulator for one sign and into an anomalous Floquet insulator for the other, so that a single parameter controls the transition in every gap at once. We construct cyclic Floquet metals for every band number, including a drive of nearest-neighbor pulses on the kagome lattice, and show that across the metal the quantized Floquet magnetization and axion coupling jump by an odd number of quanta, which makes $\nu_{\rm SW}$ measurable in the bulk.

\textit{Cone parity on the quasienergy circle.---}We consider an $N$-band Bloch unitary $U(\bm k)$ on the Brillouin torus, with $U\ket{u_a}=e^{-\ii\varepsilon_a}\ket{u_a}$ in units $\hbar=T=1$, and an antiunitary symmetry acting at fixed momentum, with a momentum-independent representation in the chosen Bloch basis~\cite{Bouhon2020},
\begin{equation}
 \Theta U(\bm k)\Theta^{-1}=U(\bm k)^{-1},
 \qquad \Theta^2=1.
 \label{eq:real}
\end{equation}
Examples are $C_{2z}T$ and $PT$ symmetry of spinless particles, which act at fixed momentum and make Bloch Hamiltonians real; a static Hamiltonian with such a symmetry gives a stroboscopic operator $e^{-\ii H}$ that obeys Eq.~\eqref{eq:real}. In a basis where $\Theta=K$ is complex conjugation, $U=U^T$ is complex symmetric and its nondegenerate eigenvectors can be chosen real~\cite{AhnReview2019,Dai2021}, and band touchings are stable points in two dimensions. Encircling a simple twofold Dirac cone reverses the sign of the real eigenvectors of both touching bands [Fig.~\ref{fig:parent_schematic}(c)], the real form of a $\pi$ Berry phase, so that the real eigenvector of each band changes sign across Dirac strings that end at its cones [Fig.~\ref{fig:parent_schematic}(b)]~\cite{Ahn2019,Wu2019,Bouhon2020}. Since a Dirac string either ends at two cones or winds around the Brillouin torus, each band touches an even number of cones~\cite{SM}, and because a band touches only the two neighboring pairs on either side, both pairs have the same cone parity. In a static spectrum, where the lowest band has a single neighbor, this forces even parity in every pair, whereas on the quasienergy circle the bands form a closed ring [Fig.~\ref{fig:parent_schematic}(a)] and odd parity in every pair is allowed.

Whether odd parity is enforced depends on $U$ as a whole, through the vectors with $U\psi^*=\psi$, which form a real vector bundle $E_U$ over the Brillouin torus, whose frames are the Takagi factorizations $U=VV^T$~\cite{Dai2021}; the bundle is defined without eigenvectors, hence regular at the cones, and oriented for $\det U=1$~\cite{SM}. Its second Stiefel--Whitney number $\nu_{\rm SW}=\langle w_2(E_U),[T^2]\rangle\in\mathbb Z_2$ is an obstruction to a smooth periodic real frame: a frame that fails at isolated points rotates around each of them along a loop in $SO(N)$, and $\nu_{\rm SW}$ is the total class of these loops~\cite{DavisKirk2001,AhnReview2019}. For $N=2$, $\nu_{\rm SW}$ is the parity of the integer Euler number of the oriented plane bundle $E_U$, whereas for $N\geq3$ it is the complete obstruction~\cite{SM}.
Our central result identifies this invariant for all $N$ with the cone parity of every neighboring pair. Let $n_g$ count the cones between the cyclically neighboring bands $g$ and $g+1$, with $g=0$ joining bands $N$ and $1$. For a smooth symmetric unitary of constant determinant whose band touchings are isolated simple twofold nodes, that is, Dirac cones, we prove
\begin{equation}
 n_g\bmod2=\nu_{\rm SW},\qquad g=0,\ldots,N-1.
 \label{eq:allwall}
\end{equation}
A frame built from the matrix logarithm of $U$, with its branch cut in the gap of pair $g$, is regular except at the cones of that pair and rotates once around each of them, so their number has the parity $\nu_{\rm SW}$ for every $g$~\cite{SM}. For $\nu_{\rm SW}=1$ no gap is open, one cone per gap is minimal, and the parity survives adding trivial orbitals, so the cyclic Floquet metal is a stable topological phase, unlike fragile and delicate topology~\cite{BouhonFragile2020,Nelson2022}.

\begin{figure*}[!t]
\centering
\import{figures/}{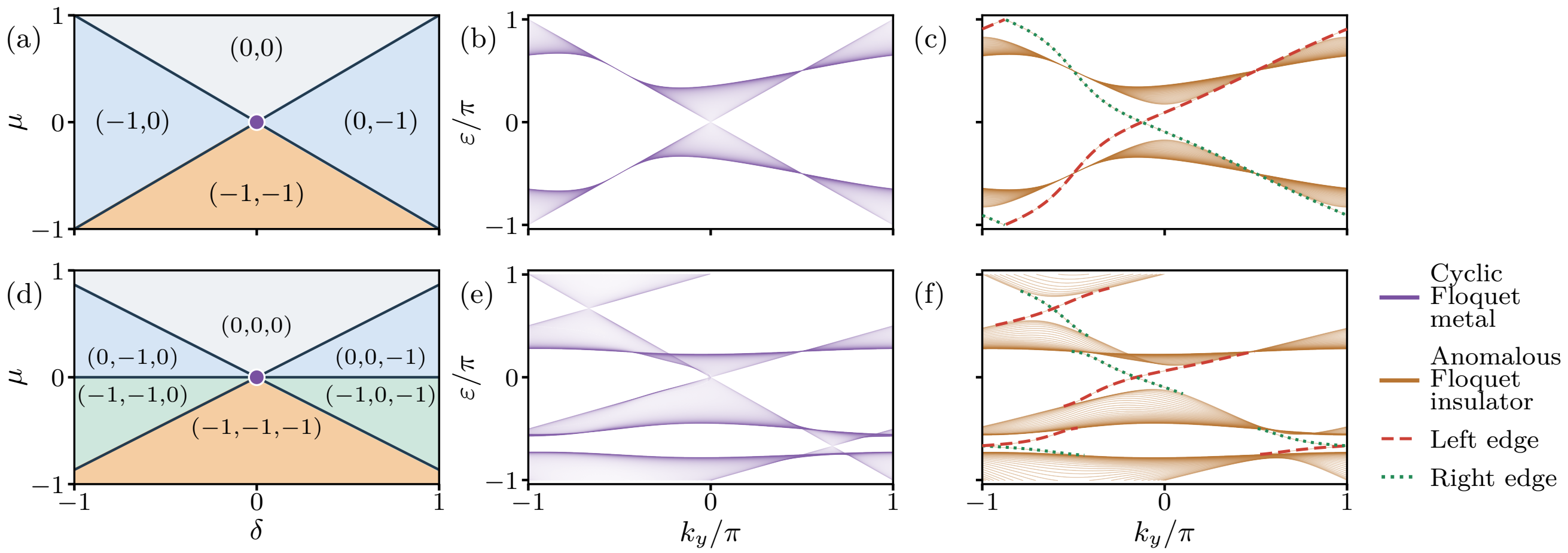}
\caption{\textbf{Cyclic Floquet metals and their descendants} for $N=2$ (top) and $N=3$ (bottom). (a,d) Phase diagrams versus uniform mass $\mu$ and relative mass $\delta$, with $m=\mu+\delta\cos k_y$ ($N=2$) and $m=\mu+\delta\sin k_y$ ($N=3$), so that the cone masses are $\mu\pm\delta$ and $\mu$, $\mu\pm\sqrt3\delta/2$, respectively. The phase boundaries meet at the cyclic Floquet metal (purple). The windings $(W_0,W_\pi)$ and $(W_0,W_{-2\pi/3},W_{2\pi/3})$, labeled by the quasienergy of the reference cut, refer to the half-space operator $\widehat U$. Gray, trivial; orange, anomalous; blue and green, Chern phases with one and two nonzero windings. (b,e) Spectra of the cyclic Floquet metals, projected along $k_x$. (c,f) Strip spectra of $\widehat U$ for the anomalous Floquet insulator at uniform negative mass: bulk (orange) and left (dashed red) and right (dotted green) edge states. The case $N=4$ is given in Ref.~\cite{SM}.}
\label{fig:concept}
\end{figure*}

\textit{Cyclic Floquet metals and their descendants.---}We now construct cyclic Floquet metals for every band number and show how they constrain the gapped phases obtained by breaking $\Theta$. With $d_0=\cos k_y$, $d_1=\sin k_y+\alpha(1-\cos k_x)$, $d_2=\sin k_x$, a mass $m$, and $\bar d=\sqrt{d_0^2+d_1^2+d_2^2+m^2}$, the minimal example is the two-band unitary
\begin{equation}
 U_{N=2}=\frac{d_0-\ii\,(d_1\sigma_z+d_2\sigma_x+m\sigma_y)}{\bar d}
 \label{eq:mainseed}
\end{equation}
whose denominator is nonvanishing for $\alpha>1/2$. At $m=0$ it is symmetric, has $\nu_{\rm SW}=1$, and has exactly two cones, at $\bm k=(0,0)$ with $\varepsilon=0$ and at $\bm k=(0,\pi)$ with $\varepsilon=\pi$: one in each gap [Fig.~\ref{fig:parent_schematic}(a)], and since $\sigma_y$ is antisymmetric, the mass breaks Eq.~\eqref{eq:real}. For $N=2$ and unit determinant, Eq.~\eqref{eq:real} is equivalent to the chiral symmetry $\sigma_yU\sigma_y=U^{-1}$, and Eq.~\eqref{eq:allwall} reduces to the parity of a known relation for chiral Floquet operators~\cite{BesshoSato2021,SM}.

For three bands, exchange orbitals $1$ and $2$, then let Eq.~\eqref{eq:mainseed} act on orbitals $1$ and $3$, leaving orbital $2$ unchanged,
\begin{equation}
 U_{N=3}=\frac{1}{\bar d}
 \begin{pmatrix}
 0&d_0-\ii d_1&-m-\ii d_2\\
 \bar d&0&0\\
 0&m-\ii d_2&d_0+\ii d_1
 \end{pmatrix}.
 \label{eq:mainthreeband}
\end{equation}
At $m=0$ it obeys Eq.~\eqref{eq:real} with $\Theta=P_{12}K$ but, unlike the two-band model, has no chiral symmetry, and a constant onsite basis change makes it symmetric~\cite{SM}. For $\alpha=3$, it has $\nu_{\rm SW}=1$ and three cones at $k_x=0$, $k_y=0,\pm2\pi/3$, with $\varepsilon=0,\mp2\pi/3$ [Fig.~\ref{fig:concept}(e)]. The extension to every band number uses cyclic couplings for even $N$ and rank-one couplings for odd $N$~\cite{SM}.

Near each cone, Eq.~\eqref{eq:mainseed} reduces to a massive Dirac Hamiltonian: at $\bm k=(0,0)$, $U_{N=2}\simeq e^{-\ii h}$ with $h=d_1\sigma_z+d_2\sigma_x+m\sigma_y$, where $d_1$ and $d_2$ vanish linearly at the cone; the cone at $(0,\pi)$ has the same form with $h\to-h$ about $\varepsilon=\pi$, and for $N=3$ the touching bands take the same form~\cite{SM}. The cone is thus a Weyl point in the space of momentum and mass, and reversing the mass at a cone changes the winding $W_g$ of its gap by a charge $Q_p=\pm1$ and leaves the other gaps unchanged~\cite{Nathan2015,Unal2019}. Reversing all cone masses therefore gives
\begin{equation}
 \Delta W_g=\sum_{p=1}^{n_g}Q_p\equiv\nu_{\rm SW}\pmod 2,
 \label{eq:main_response_jump}
\end{equation}
for every gap $g$, since $n_g\equiv\nu_{\rm SW}$, provided each gap closes only at its own cones and each mass changes sign to first order~\cite{SM}. Since band Chern numbers are differences of neighboring windings~\cite{Rudner2013}, if they vanish on both sides, the two common windings differ by an odd integer, and at least one descendant is anomalous.

Figure~\ref{fig:concept}(a,d) shows the resulting phase diagrams versus a uniform mass $\mu$ and a relative mass $\delta$ between the cones: the zero lines of the cone masses are the phase boundaries and meet at the cyclic Floquet metal. A dominant relative mass gives Chern phases, whereas a uniform mass gives all cones the same charge, so each band receives opposite charges from the cones above and below it: all band Chern numbers stay zero while every winding shifts by one unit~\cite{SM}, a transfer that is possible only on the quasienergy circle. The parent thus organizes its phase diagram as the Dirac point of graphene organizes Haldane's, except that a uniform mass, which gaps graphene trivially, here gives an anomalous phase for one sign.

\textit{Anomaly at the edge.---}In our models the vacuum outside a sample is equivalent to the trivial descendant, so an edge of the anomalous descendant is a domain wall across which the cone masses reverse sign. As a sign change of the mass binds the Jackiw--Rebbi mode~\cite{JackiwRebbi1976}, each Weyl charge transferred across the wall binds one chiral mode, now in every gap at once. To compute $\widehat U(k_y)$ explicitly on the half-space, which keeps translation invariance along $y$, we follow Graf and Tauber~\cite{Graf2018}, write $U$ as a product of exponentials of local Hermitian generators, and truncate each generator at the edge, which keeps the half-space operator unitary. In our models two factors suffice: an onsite unitary $B_N$ and a rotation $e^{-\ii\phi Q_C}$ about the flat-band Chern Hamiltonian
\begin{equation}
 Q_C(\bm k)=\frac{d_1\sigma_x-d_0\sigma_y-d_2\sigma_z}{\sqrt{d_0^2+d_1^2+d_2^2}},
 \qquad Q_C^2=\id,
 \label{eq:chernquench}
\end{equation}
whose positive band has Chern number $+1$. For two bands, $B_2=-\ii\sigma_y$ and $U_{N=2}=e^{-\ii\phi Q_C}B_2$, with a momentum-dependent angle $\phi$ that runs from $0$ to $\pi$ as the mass runs from $+\infty$ to $-\infty$; for general $N$, $B_N$ is another onsite unitary and $Q_C$ acts on two orbitals~\cite{SM}. Truncating $\phi Q_C$ at the edge, $\mathsf T_x(\phi Q_C)$, gives the half-space operator $\widehat U(k_y)=e^{-\ii\mathsf T_x(\phi Q_C)}B_N$~\cite{SM}.

For $\mu\to+\infty$, $\phi\to0$ and $\widehat U=B_N$, as in the bulk. For $\mu\to-\infty$, $\phi\to\pi$ and $e^{-\ii\pi Q_C}=-\id$, but the truncated $Q_C$ has one chiral edge mode, because the Chern number of its positive band has no counterpart outside the half-space. Its eigenvalue runs from $-1$ to $+1$ as $k_y$ runs over its period, so its quasienergy under $e^{-\ii\pi\mathsf T_x(Q_C)}$ winds once and crosses every gap. Hence $W_g=-1$ for $\mu<0$ and $W_g=0$ for $\mu>0$~\cite{SM}, a chiral edge flow over a trivial bulk~\cite{Rudner2013}, also seen at finite mass in Fig.~\ref{fig:concept}(c,f).

\textit{Creating the parent by driving.---}Since the evolution over one period starts at the identity, where $\nu_{\rm SW}=0$, no drive that obeys Eq.~\eqref{eq:real} at all times can create a cyclic Floquet metal, which it would deform to the identity within symmetric unitaries, so that the micromotion must leave the symmetry class during the period and return to it at the end. More generally, we prove that a drive whose outer segments are transposes of each other, such as the conventional time-symmetric protocol $H(t)^T=H(T-t)$, gives $U=AMA^T$ with symmetric $M$ and $\nu_{\rm SW}(U)=\nu_{\rm SW}(M)$~\cite{SM}, so that the middle segment has to generate the obstruction.
\begin{figure}[!t]
\centering
\import{figures/}{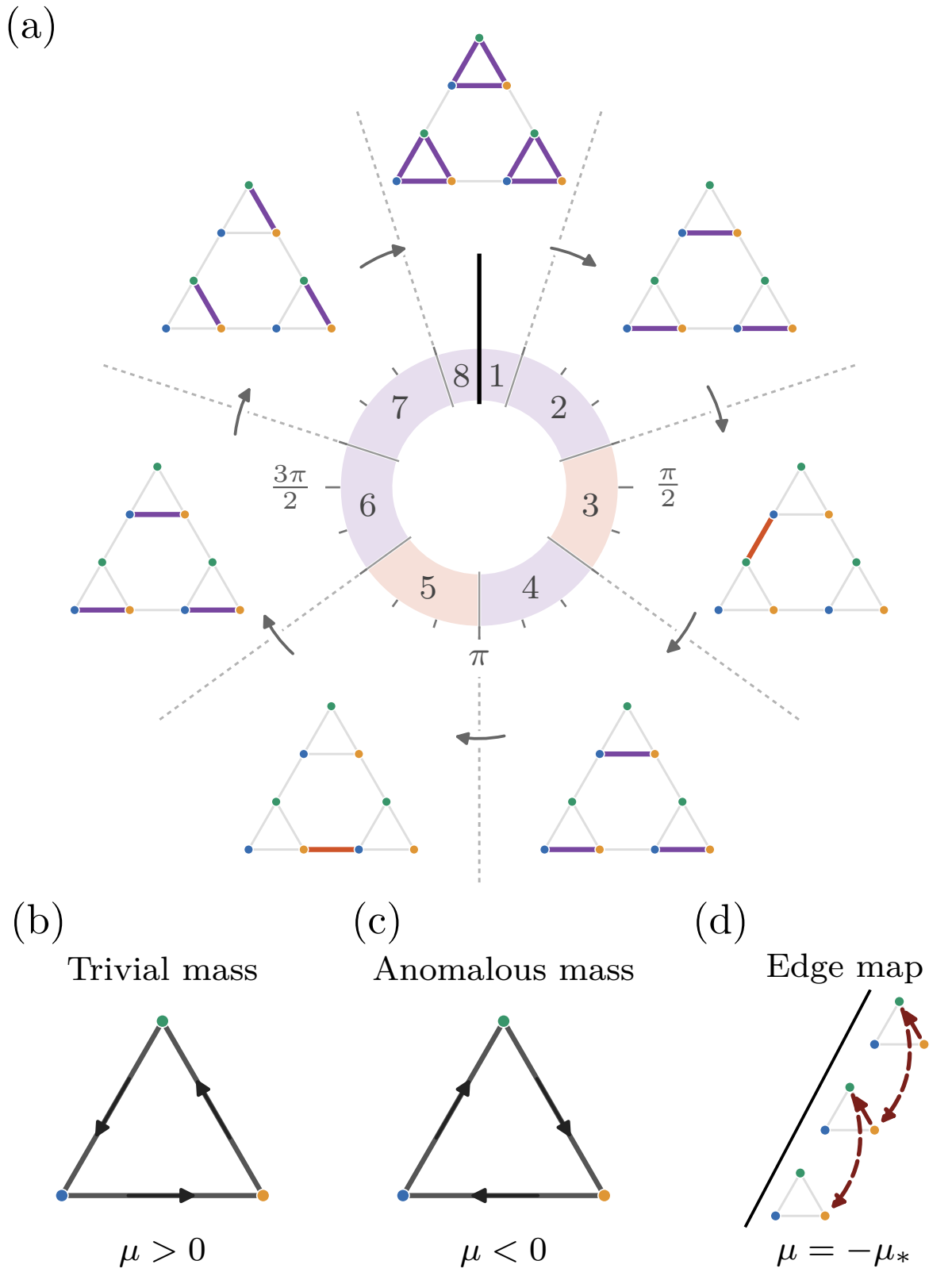}
\caption{\textbf{Nearest-neighbor kagome drive.} (a) One period, read clockwise: a triangle pulse $U_\triangle$, six nearest-neighbor exchanges, and a second $U_\triangle$, drawn on three unit cells with sublattices $A$, $B$, $C$ (blue, orange, green) and active intracell (purple) and intercell (red) bonds; the clock gives the drive phase $2\pi t/T$ for equal hopping magnitudes. (b,c) Mass pulse, an imaginary hopping $-\ii|\mu|$ along the arrows: trivial phase for $\mu>0$, anomalous for $\mu<0$. (d) Edge trajectory at $\mu=-\mu_*$, advancing one cell every two periods.}
\label{fig:implementation}
\end{figure}
Our two-pulse models satisfy this constraint, since one pulse generates the onsite factor $B_N$, which is not symmetric, and a second pulse generates the Chern factor; truncating the pulses at the edge gives exactly $\widehat U$~\cite{SM}. Since the Chern pulse has exponentially decaying tails, this drive is local but not of finite range.

For three bands we find a drive in which every pulse is onsite or acts on nearest neighbors of the kagome lattice, which removes these tails [Fig.~\ref{fig:implementation}(a)]. Its core is a sequence of six exchanges of neighboring sites, each a complete transfer without a phase~\cite{SM}, which moves every particle along a path that returns it to its own sublattice, translated by $-\bm a_1$, $-\bm a_2$, or $\bm a_1+\bm a_2$, so that in the Bloch basis
\begin{equation}
 D=\diag(e^{\ii k_1},e^{\ii k_2},e^{-\ii(k_1+k_2)}),\qquad k_j=\bm k\cdot\bm a_j.
 \label{eq:kagomeD}
\end{equation}
Each translation twists the real bundle like a M\"obius band: a diagonal unitary is symmetric, and the real vectors of its entry $e^{\ii k_1}$, those with $e^{\ii k_1}\psi^*=\psi$, are the real multiples of $e^{\ii k_1/2}$, which changes sign once around the $k_1$ cycle. The three sublattices twist along $k_1$, along $k_2$, and along both, and these three twists together give $\nu_{\rm SW}=1$ by the Whitney product formula~\cite{SM}.

The eigenvalues of $D$ coincide along whole lines such as $k_1=k_2$, so we isolate the cones by a triangle pulse $U_\triangle=e^{-\ii\pi H_\triangle/6}$ before and after $D$, where $H_\triangle$ hops with unit amplitude along the three bonds of each upward triangle. With a constant phase that only shifts all quasienergies~\cite{SM}, this gives
\begin{equation}
 U_{\rm kag}=e^{-\ii\pi/3}U_\triangle D U_\triangle.
 \label{eq:mainkagome}
\end{equation}
Since $U_\triangle$ is symmetric, the two identical pulses have the form $AMA^T$ and leave $\nu_{\rm SW}=1$ unchanged, while they mix the sublattices, so that a degeneracy survives only where all three translation phases coincide, at $k_1=k_2=2\pi\ell/3$, and we obtain exactly three Dirac cones, at $\varepsilon=0,\mp2\pi/3$~\cite{SM}. For a momentum-independent symmetry and constant determinant, three bands are moreover the minimum for a cyclic Floquet metal of strictly finite range~\cite{SM}.

In the last step a ninth pulse, an imaginary hopping $\mu$ around each upward triangle, gaps all three cones, and every gap stays open for $0<|\mu|\leq\mu_*=\pi/(3\sqrt3)$ [Fig.~\ref{fig:implementation}(b,c)]. At $|\mu|=\mu_*$ the bulk bands are flat, which allows us to follow the edge exactly: for $\mu=-\mu_*$ a particle on the edge advances by one cell every two periods [Fig.~\ref{fig:implementation}(d)], whereas for $\mu=+\mu_*$ every edge trajectory closes. This translation is the chiral edge mode in its simplest form, and by continuity $W_g=+1$ in every gap for $-\mu_*\leq\mu<0$, the opposite chirality to the two-pulse models, and $W_g=0$ for $0<\mu\leq\mu_*$, with vanishing band Chern numbers~\cite{SM}.

\textit{Quantized responses.---}We now show that the parity rule also constrains bulk responses that are measurable without an edge. In a phase with vanishing band Chern numbers, the common winding $W_g$ determines the spectral Floquet magnetization, the response of the Floquet density of states in one quasienergy zone to a magnetic field, $\mathcal M_F=(\hbar\Omega/\Phi_0)\,W_g$ with $\Omega=2\pi/T$ and $\Phi_0=h/e$~\cite{PeraltaGavensky2025}. It also determines the integer lift of the Chern--Simons axion coupling, $\theta_{\rm CS}^F=-2\pi W_g$, which appears in the cross response between the photon-domain polarization and the magnetic field~\cite{PeraltaGavensky2026,SM}. Across a parent whose descendants both have vanishing band Chern numbers, Eq.~\eqref{eq:main_response_jump} gives
\begin{equation}
 \nu_{\rm SW}
 =\frac{\Delta\theta_{\rm CS}^F}{2\pi}\bmod2
 =-\frac{\Phi_0\Delta\mathcal M_F}{\hbar\Omega}\bmod2.
 \label{eq:main_response_parity}
\end{equation}
In both of our constructions the jump is a single quantum in magnitude, $e/T$ in magnetization and $2\pi$ in $\theta_{\rm CS}^F$.

\textit{Conclusion.---}We have shown that a symmetry at fixed momentum that makes the eigenstates real turns the accidental gap closings of a Floquet system into enforced ones, an odd number of cones in every gap for $\nu_{\rm SW}=1$, and that the descendants on the two sides of the resulting cyclic Floquet metal differ by an odd winding in every gap. In the nearest-neighbor kagome drive, the anomaly appears as an exact edge translation. Since the parity rule requires only a local unitary with fixed determinant and the symmetry of Eq.~\eqref{eq:real}, and no micromotion, it applies equally to unitaries without an underlying Hamiltonian drive, such as discrete quantum walks, quantum circuits, and lossless photonic networks~\cite{Delplace2017,Maczewsky2017,Hu2015}. The kagome drive uses only nearest-neighbor exchanges and triangle pulses, the elementary operations of the cold-atom and photonic platforms in which anomalous Floquet phases have been observed~\cite{Wintersperger2020,Mukherjee2017,Maczewsky2017}, and we expect the parity rule to be observable there as a quantized jump of the spectral Floquet magnetization across the cyclic Floquet metal~\cite{PeraltaGavensky2025}.

\begin{acknowledgments}
\textit{Acknowledgments.---}The author thanks C.~Dag, T.~Oka, L.~Peralta Gavensky, and G.~Usaj for useful conversations, and Y.~Kharchenka and S.~Chaudhary for reading the manuscript. This work was supported by a JSPS Fellowship. The language model Claude Opus~5.5 (Anthropic) was used to improve the presentation and the language; the author takes full responsibility for the content.
\end{acknowledgments}

\textit{Data availability.---}The data supporting this study are available from the author upon request.

\bibliographystyle{apsrev4-2}
\bibliography{references}
\let\addcontentsline\origaddcontentsline
\clearpage
\providecommand{\new}[1]{#1}
\onecolumngrid
\makeatletter
\def\set@footnotewidth{\set@footnotewidth@mlt\@ne}%
\onecolumn@grid@setup
\def\open@column@one#1{%
 \unvbox\pagesofar
 \@ifvoid{\footsofar}{}{\insert\footins\bgroup\unvbox\footsofar\egroup\penalty\z@}%
 \gdef\thepagegrid{one}%
 \global\pagegrid@col#1%
 \global\pagegrid@cur\@ne
 \global\count\footins\@m
 \set@column@hsize\pagegrid@col
 \set@colht
}%
\global\count\footins\@m
\makeatother
\raggedbottom
\setlength{\skip\footins}{8pt plus 2pt minus 2pt}
\setcounter{secnumdepth}{3}
\setcounter{section}{0}
\setcounter{equation}{0}
\renewcommand{\thesection}{S\arabic{section}}
\renewcommand{\thesubsection}{\thesection.\Alph{subsection}}
\renewcommand{\thesubsubsection}{\thesubsection.\arabic{subsubsection}}
\makeatletter
\renewcommand{\p@subsection}{}
\renewcommand{\p@subsubsection}{}
\makeatother
\renewcommand{\theequation}{S\arabic{equation}}
\renewcommand{\theHsection}{supp.\arabic{section}}
\renewcommand{\theHequation}{supp.\arabic{equation}}
\setcounter{figure}{0}
\renewcommand{\thefigure}{S\arabic{figure}}
\renewcommand{\theHfigure}{supp.\arabic{figure}}
\setcounter{table}{0}
\renewcommand{\thetable}{S\arabic{table}}
\renewcommand{\theHtable}{supp.\arabic{table}}
\begin{center}
{\large\bfseries Supplemental Material}\par\medskip
 {\large Stiefel--Whitney Parents of Anomalous Floquet Phases}
\end{center}
\setcounter{tocdepth}{2}
\tableofcontents
\bigskip
\newpage
\section{Overview}
\new{The Supplemental Material proves the statements of the Letter in the order of a single argument, and Table~\ref{tab:roadmap} lists where each statement is proved.}

\begin{table}[h]
\caption{\textbf{Where the statements of the Letter are proved.}}
\label{tab:roadmap}
\begin{ruledtabular}
\begin{tabular}{p{0.56\linewidth}ll}
Statement of the Letter & Section & Result\\
\hline
All neighboring band pairs share one cone parity; even in a static spectrum & \ref{sec:countingrule} & Eq.~\eqref{eq:parityproof}\\
Definition of $\nu_{\rm SW}$ through the real (Takagi) bundle & \ref{sec:eigenframecontrast} & Eq.~\eqref{eq:swdefinitionproof}\\
Cone parity of every pair equals $\nu_{\rm SW}$, Eq.~\eqref{eq:allwall} & \ref{sec:allwalltheorem} & Eq.~\eqref{eq:swallwalls}\\
Stability under trivial orbitals; two-band chiral case; three bands for finite range & \ref{sec:classification} & Eqs.~\eqref{eq:stability}, \eqref{eq:detmonomial}\\
Cyclic Floquet metals for every $N$, Eqs.~\eqref{eq:mainseed} and \eqref{eq:mainthreeband} & \ref{sec:constructions} & Eqs.~\eqref{eq:degree}, \eqref{eq:oddnodes}\\
Windings, Chern numbers, and phase diagrams of Fig.~\ref{fig:concept} & \ref{sec:windings}--\ref{sec:massjunctions} & Table~\ref{tab:chambers}\\
Odd winding jump across the parent, Eq.~\eqref{eq:main_response_jump} & \ref{sec:responsejump} & Eq.~\eqref{eq:response_parity_general}\\
The drive must leave the symmetry class; $U=AMA^T$ & \ref{sec:leaveclass} & Eq.~\eqref{eq:congruencebundle}\\
Two-pulse drives and absolute windings, $W_g=-1$ for $\mu<0$ & \ref{sec:quench}, \ref{sec:fredholm} & Eq.~\eqref{eq:allgapsdrive}\\
Kagome drive: three cones, $\nu_{\rm SW}=1$, $W_g=+1$ for $\mu<0$ & \ref{sec:kagome} & Eq.~\eqref{eq:kagomeW}\\
Parity of the response jumps, Eq.~\eqref{eq:main_response_parity} & \ref{sec:responses} & Eq.~\eqref{eq:response_parity_observable}\\
\end{tabular}
\end{ruledtabular}
\end{table}

\section{Cone parity and the Stiefel--Whitney theorem}\label{sec:topology}\label{sec:conventions}
\new{This section proves Eq.~\eqref{eq:allwall} of the Letter in three steps. Section~\ref{sec:countingrule} shows, without any invariant, that all band pairs share one cone parity; Sec.~\ref{sec:eigenframecontrast} defines the real bundle of $U$ and its Stiefel--Whitney number; and Sec.~\ref{sec:allwalltheorem} proves that this number is the common parity. Section~\ref{sec:classification} then discusses what the theorem implies beyond the parity. To fix the setting, we consider} the stroboscopic operator of an $N$-band lattice, a smooth unitary $N\times N$ matrix $U(\bm k)$ on the Brillouin torus with quasienergies $\varepsilon_a(\bm k)$ defined by
\begin{equation}
 U(\bm k)\ket{u_a}=e^{-\ii\varepsilon_a}\ket{u_a}
\end{equation}
in units $\hbar=T=1$~\cite{Kitagawa2010,RudnerLindner2020}. The quasienergies are defined only modulo $2\pi$, so the bands are ordered cyclically around a circle. The neighboring bands $g$ and $g+1$ form the pair $g=1,\ldots,N-1$, and bands $N$ and $1$, which are neighbors across the point where the circle closes, form the pair $g=0$. Band $a$ is thus flanked by the pairs $a-1$ and $a$ modulo $N$ [Fig.~\ref{fig:sm:punctured}(d)].
The protecting symmetry is an antiunitary operator $\Theta$ that acts at fixed momentum, with a momentum-independent representation in the Bloch basis, and relates $U$ to its inverse,
\begin{equation}
 \Theta U(\bm k)\Theta^{-1}=U(\bm k)^{-1},\qquad \Theta^2=1.
 \label{eq:SMreal}
\end{equation}
Such symmetries make the Bloch states real~\cite{Ahn2019,Bouhon2020}; examples are $C_{2z}T$ and $PT$ for spinless particles, which act in graphene as $\sigma_xK$ with $K$ complex conjugation, and a static Hamiltonian with $\Theta H\Theta^{-1}=H$ satisfies Eq.~\eqref{eq:SMreal} with $U=e^{-\ii H}$. The symmetry is imposed on the stroboscopic operator only; how a drive reaches it is discussed in Sec.~\ref{sec:leaveclass}. For instance, $\Theta=K$ for our two-band model and $\Theta=P_{12}K$ for the three-band model of the Letter, where $P_{12}$ exchanges the first two orbitals. The condition $\Theta^2=1$ makes the matrix of $\Theta$ symmetric and unitary, so it has a Takagi factorization, the unitary analogue of diagonalizing a real symmetric matrix by an orthogonal one~\cite{Takagi1925,HornJohnson2013}, and $\Theta=V_0V_0^TK$ with a constant unitary $V_0$. The basis change $\psi\mapsto V_0^\dagger\psi$ brings the symmetry to $\Theta=K$, and we henceforth use this basis. Eq.~\eqref{eq:SMreal} then states that $U$ is complex symmetric,
\begin{equation}
 U^T=U.
\end{equation}
Writing $U=A+\ii B$ with real symmetric $A$ and $B$, unitarity gives $[A,B]=0$, so $A$ and $B$ share a real orthonormal eigenbasis, and the eigenvectors of $U$ can be chosen real~\cite{AhnReview2019}.
\new{The theorem assumes simple cones, which is the generic case because} the symmetry removes one Pauli component, so that the splitting of two touching quasienergies is real symmetric, with components along $\sigma_z$ and $\sigma_x$ only~\cite{Ahn2019,AhnReview2019}. Two real coefficients must vanish at a touching, which in two dimensions gives isolated cones, stable under symmetric perturbations; a $\sigma_y$ term breaks the symmetry and opens the gap, as the mass in Eq.~\eqref{eq:mainseed}. Generic symmetric maps from the torus have only simple cones, at which the two real coefficients vanish transversely, and any smooth symmetric map of constant determinant can be perturbed into this situation.\footnote{A symmetric $r\times r$ splitting block has $r(r+1)/2-1$ traceless components, so an $r$-fold degeneracy has codimension $2$ for $r=2$ and $5$ for $r=3$, and two simultaneous twofold degeneracies have codimension four; the statement follows from the transversality theorem. Two generic resolutions joined by a generic homotopy have the same $\#\mathcal N_g\bmod2$, since both equal $\nu_{\rm SW}$ by Eq.~\eqref{eq:swallwalls}.} This covers the even constructions of Sec.~\ref{sec:even}, whose cones of different pairs coincide in momentum.
\subsection{The counting rule}\label{sec:countingrule}
\new{Without any invariant, we first show that every band touches an even number of cones, so that the two pairs flanking a band, and hence all pairs, have the same cone parity, which must be even in a static spectrum and may be odd on the quasienergy circle.}
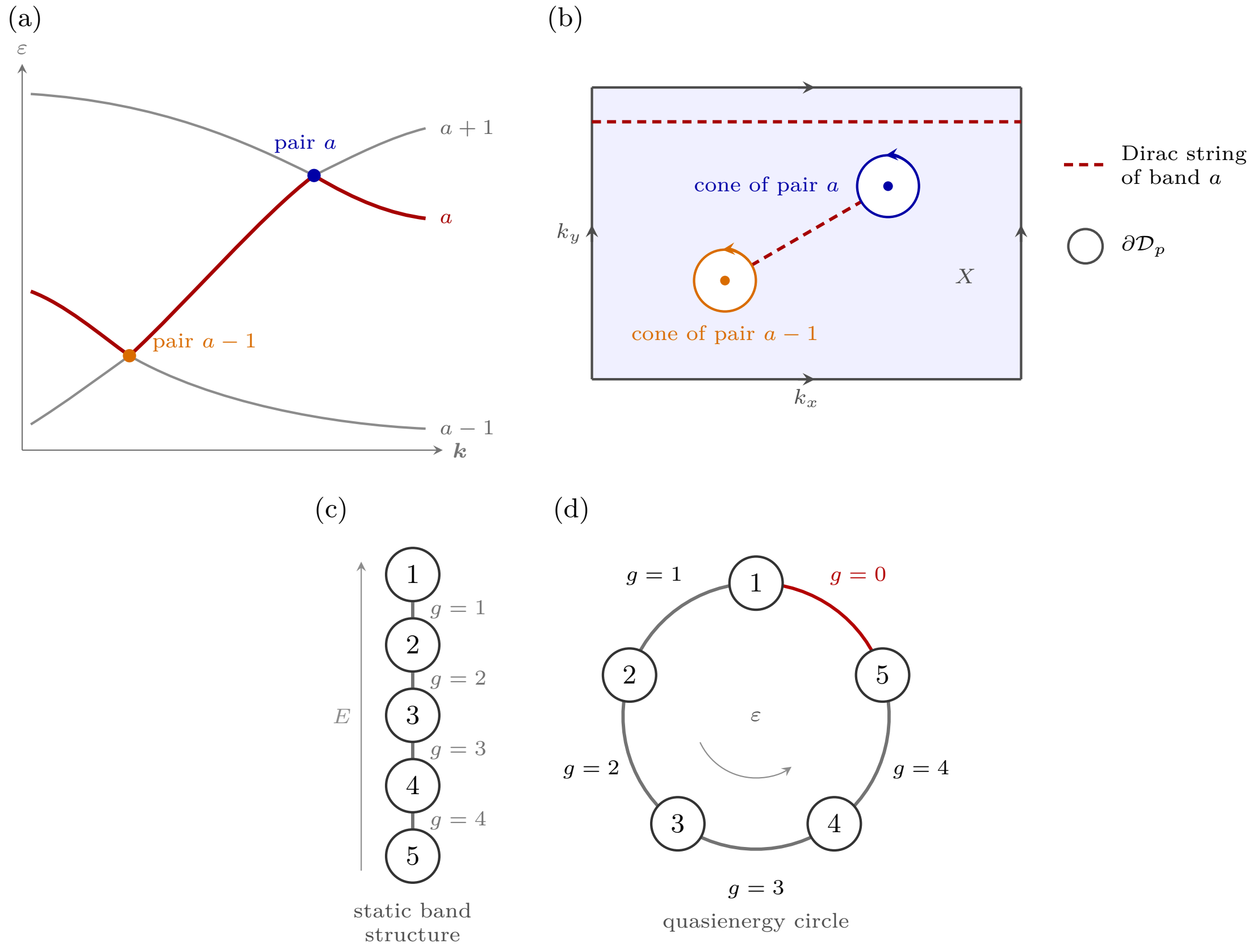
\begin{figure}[!htb]
\centering
\begin{tabular}{@{}l@{\hspace{1.2em}}l@{}}
(a)&(b)\\
\raisebox{-.5\height}{
\begin{tikzpicture}[font=\small]
  \draw[-stealth,black!55] (0,-2.3)--(0,2.2) node[above,font=\scriptsize]{$\varepsilon$};
  \draw[-stealth,black!55] (0,-2.3)--(4.9,-2.3) node[right,font=\scriptsize]{$\bm k$};
  \draw[thick,black!45] (0.1,1.85) .. controls (1.6,1.75) and (2.6,1.3) .. (3.4,0.9)
                         .. controls (3.9,1.15) and (4.3,1.35) .. (4.7,1.45);
  \draw[very thick,red!65!black] (0.1,-0.45) .. controls (0.5,-0.6) and (0.9,-0.95) .. (1.25,-1.2)
                         .. controls (1.9,-0.6) and (2.8,0.45) .. (3.4,0.9)
                         .. controls (3.9,0.6) and (4.3,0.45) .. (4.7,0.4);
  \draw[thick,black!45] (0.1,-2.0) .. controls (0.5,-1.75) and (0.9,-1.45) .. (1.25,-1.2)
                         .. controls (2.2,-1.75) and (3.6,-2.0) .. (4.7,-2.05);
  \fill[orange!85!black] (1.25,-1.2) circle (2.2pt);
  \fill[blue!65!black] (3.4,0.9) circle (2.2pt);
  \node[font=\scriptsize,anchor=west,text=black!60] at (4.75,1.45) {$a+1$};
  \node[font=\scriptsize,anchor=west,text=red!65!black] at (4.75,0.4) {$a$};
  \node[font=\scriptsize,anchor=west,text=black!60] at (4.75,-2.05) {$a-1$};
  \node[font=\scriptsize,text=orange!85!black,anchor=west] at (1.4,-1.05) {pair $a-1$};
  \node[font=\scriptsize,text=blue!65!black,anchor=south] at (3.3,1.05) {pair $a$};
\end{tikzpicture}}&\raisebox{-.5\height}{
\begin{tikzpicture}[font=\small,scale=1.0]
  \fill[blue!6] (0,0) rectangle (5,3.4);
  \draw[thick,black!70,postaction={decorate}] (0,0)--(5,0);
  \draw[thick,black!70] (0,3.4)--(5,3.4);
  \draw[thick,black!70] (0,0)--(0,3.4);
  \draw[thick,black!70] (5,0)--(5,3.4);
  \foreach \y in {0,3.4}{\draw[-stealth,thick,black!70] (2.4,\y)--(2.6,\y);}
  \foreach \x in {0,5}{\draw[-stealth,thick,black!70] (\x,1.6)--(\x,1.8);}
  \node[font=\scriptsize,text=black!70,anchor=north] at (2.5,0) {$k_x$};
  \node[font=\scriptsize,text=black!70,anchor=east] at (0,1.7) {$k_y$};
  \draw[red!65!black,line width=1.1pt,dash pattern=on 3pt off 2pt] (1.55,1.15)--(3.45,2.25);
  \draw[red!65!black,line width=1.1pt,dash pattern=on 3pt off 2pt] (0,3.0)--(5,3.0);
  \foreach \x/\y/\c/\lab in {1.55/1.15/orange!85!black/{a-1},3.45/2.25/blue!65!black/{a}}{
    \fill[white] (\x,\y) circle (0.36);
    \draw[thick,\c] (\x,\y) circle (0.36);
    \draw[-stealth,thick,\c] ([shift={(\x,\y)}]40:0.36) arc[start angle=40,end angle=95,radius=0.36];
    \fill[\c] (\x,\y) circle (1.6pt);
  }
  \node[font=\scriptsize,text=orange!85!black,anchor=north] at (1.55,0.74) {cone of pair $a-1$};
  \node[font=\scriptsize,text=blue!65!black,anchor=east] at (3.0,2.25) {cone of pair $a$};
  \node[font=\scriptsize,text=black!70] at (4.35,1.2) {$X$};
  \draw[red!65!black,line width=1.1pt,dash pattern=on 3pt off 2pt] (5.5,2.5)--(6.0,2.5);
  \node[font=\scriptsize,anchor=west,align=left] at (6.05,2.5) {Dirac string\\of band $a$};
  \draw[thick,black!70] (5.75,1.55) circle (0.2);
  \node[font=\scriptsize,anchor=west,align=left] at (6.05,1.55) {$\partial\mathcal D_p$};
\end{tikzpicture}}
\end{tabular}\\[1.5ex]
\begin{tikzpicture}[font=\small,
  band/.style={circle,draw=black!80,fill=white,thick,minimum size=6.2mm,inner sep=0pt},
  pair/.style={line width=1.1pt,color=#1},pair/.default=black!55]
\begin{scope}
  \node[font=\small] at (-0.95,0.75) {(c)};
  \foreach \i in {1,...,5}{\node[band] (c\i) at (0,{-(\i-1)*0.82}) {\i};}
  \foreach \i/\j/\g in {1/2/1,2/3/2,3/4/3,4/5/4}{
    \draw[pair] (c\i)--(c\j) node[midway,right=2pt,font=\scriptsize]{$g=\g$};}
  \node[font=\scriptsize,align=center,text=black!70] at (0,-4.05) {static band\\structure};
  \draw[-stealth,black!45] (-0.6,-3.45)--(-0.6,0.15) node[midway,left,font=\scriptsize]{$E$};
\end{scope}
\begin{scope}[xshift=4.0cm,yshift=-1.65cm]
  \node[font=\small] at (-2.15,2.4) {(d)};
  \draw[black!25,line width=0.6pt] (0,0) circle (1.55);
  \foreach \i in {1,...,5}{\coordinate (q\i) at ({90+(\i-1)*72}:1.55);}
  \foreach \i/\j/\g/\a in {1/2/1/126,2/3/2/198,3/4/3/270,4/5/4/342}{
    \draw[pair] (q\i) arc[start angle={90+(\i-1)*72},end angle={90+\i*72},radius=1.55];
    \node[font=\scriptsize] at (\a:2.02) {$g=\g$};}
  \draw[pair={red!70!black}] (q5) arc[start angle=378,end angle=450,radius=1.55];
  \node[font=\scriptsize,text=red!70!black] at (54:2.02) {$g=0$};
  \foreach \i in {1,...,5}{\node[band] at (q\i) {\i};}
  \draw[-stealth,black!45] (205:0.72) arc[start angle=205,end angle=305,radius=0.72];
  \node[font=\scriptsize,text=black!70] at (0,0) {$\varepsilon$};
  \node[font=\scriptsize,align=center,text=black!70] at (0,-2.4) {quasienergy circle};
\end{scope}
\end{tikzpicture}
\caption{\textbf{Counting the cones of one band.} (a) Along a cut through the Brillouin zone, band $a$ (red) touches band $a-1$ at cones of pair $a-1$ (orange) and band $a+1$ at cones of pair $a$ (blue). (b) The punctured Brillouin torus, with opposite edges identified. Small disks $\mathcal D_p$ around the cones of band $a$ are removed, leaving the surface $X$. The real eigenvector of band $a$ changes sign across Dirac strings (dashed), which end at its cones or wind around the torus; since the boundaries $\partial \mathcal D_p$ together bound $X$, the number $n_{a-1}+n_a$ of cones of band $a$ is even. (c,d) Bands as nodes and pairs as links for $N=5$. (c) In a static spectrum the end bands have a single pair, which forces even parity in every pair. (d) On the quasienergy circle the pair $g=0$ closes the chain into a ring, and all pairs share one parity, which may be odd.}
\label{fig:sm:punctured}\label{fig:sm:counting}
\end{figure}
Band $a$ touches its two neighbors at the cones of pairs $a-1$ and $a$ [Fig.~\ref{fig:sm:punctured}(a)]. We remove a small disk $\mathcal D_p$ around each of these cones $p$ and call the remaining surface $X$ [Fig.~\ref{fig:sm:punctured}(b)]. On $X$ band $a$ is nondegenerate and has a real eigenvector $v_a(\bm k)$, defined up to a sign. Continued along a closed loop $\gamma$ in $X$, the eigenvector returns as $s_\gamma v_a$ with a sign $s_\gamma=\pm1$, and a loop with $s_\gamma=-1$ is twisted like a M\"obius band. These signs form the first Stiefel--Whitney class of the eigenline bundle of band $a$~\cite{Nakahara2003,AhnReview2019}.\footnote{The real lines $\mathbb R\,v_a(\bm k)$ form a real line bundle $E_a\to X$, and $s_\gamma=(-1)^{\langle w_1(E_a),[\gamma]\rangle}$ with $w_1(E_a)\in H^1(X;\mathbb Z_2)$~\cite{Nakahara2003}.} Around a cone, with $(d_z,d_x)=|\bm d|(\cos\varphi,\sin\varphi)$ the splitting of the two touching bands, the eigenvectors of $d_z\sigma_z+d_x\sigma_x$ are
\begin{equation*}
  v_+(\varphi)=\bigl(\cos\tfrac\varphi2,\ \sin\tfrac\varphi2\bigr),\qquad
  v_-(\varphi)=\bigl(-\sin\tfrac\varphi2,\ \cos\tfrac\varphi2\bigr),
\end{equation*}
and both change sign as $\varphi$ runs from $0$ to $2\pi$. Going once around a simple cone therefore flips the sign of the eigenvectors of the two touching bands, while the eigenvectors of all other bands return unchanged~\cite{Ahn2019,Wu2019}. Let $s_p$ be the sign around the circle $\partial \mathcal D_p$, so that $s_p=-1$ exactly at the cones of band $a$. The circles $\partial \mathcal D_p$ together bound $X$: in the square of Fig.~\ref{fig:sm:punctured}(b), going around all of them is equivalent to going around the edge of the square, whose opposite edges are traversed in opposite directions and cancel. The signs therefore multiply to one, whatever the signs along the two cycles of the torus.\footnote{Equivalently, the sum of the $\partial \mathcal D_p$ vanishes in $H_1(X;\mathbb Z_2)$~\cite{Hatcher2002}.} With $n_g$ the number of cones of pair $g$,
\begin{equation}
  \prod_ps_p=(-1)^{n_{a-1}+n_a}=1,\qquad\text{so}\qquad n_{a-1}+n_a\equiv0\pmod2 .
  \label{eq:parityproof}
\end{equation}
Hence all pairs share one parity\new{, and} in a static band structure the lowest band has no lower neighbor, so $n_0=0$ and every parity is even [Fig.~\ref{fig:sm:punctured}(c)], in agreement with the pairing of cones in static real bands~\cite{NielsenNinomiya1981a,NielsenNinomiya1981b,Ahn2019}. On the quasienergy circle every band has two neighbors, and odd parity is allowed [Fig.~\ref{fig:sm:punctured}(d)]: the patterns $(1,1,1)$ and $(1,1,1,1)$ satisfy Eq.~\eqref{eq:parityproof}, while $(2,1,1)$ does not.

\subsection{The real bundle and its Stiefel--Whitney number}\label{sec:eigenframecontrast}
\new{Since the counting rule allows odd parity but does not enforce it, deciding which parity occurs requires an invariant of $U$ as a whole.} The eigenvectors are undefined at the cones, so the invariant must be built from a frame that stays regular \new{there; we construct it from the Takagi factorization and define $\nu_{\rm SW}$ as its obstruction, Eq.~\eqref{eq:swdefinitionproof}.} \new{The symmetry $\Theta$ provides such a frame: by Eq.~\eqref{eq:SMreal}, the antiunitary map $\psi\mapsto U\Theta\psi$ squares to one, $(U\Theta)^2=U(\Theta U\Theta^{-1})\Theta^2=UU^{-1}=\id$, so it acts at every momentum like a complex conjugation, and the vectors it leaves fixed form a real subspace of $\mathbb C^N$. In the basis $\Theta=K$, these are} the vectors that satisfy the reality condition
\begin{equation}
  U\psi^*=\psi .
  \label{eq:takagibundleproof}
\end{equation}
For $U=\id$ these are the real vectors\new{, and in general a} symmetric unitary has a Takagi factorization $U=VV^T$ with unitary $V$~\cite{Takagi1925,HornJohnson2013}, and the solutions are then $\psi=Vx$ with real $x\in\mathbb R^N$, since $U(Vx)^*=VV^TV^*x=Vx$: the real space $\mathbb R^N$ rotated by $V$. At every momentum they form a real $N$-dimensional subspace of $\mathbb C^N$, and over the Brillouin torus \new{they form the real vector bundle
\begin{equation}
  E_U=\bigl\{(\bm k,\psi)\in T^2\times\mathbb C^N:\ U(\bm k)\psi^*=\psi\bigr\},
  \label{eq:EUdefinition}
\end{equation}
the real (Takagi) bundle of $U$, whose fiber over $\bm k$ is the real space $V(\bm k)\mathbb R^N$. It is} smooth also at degeneracies, since the projector $\psi\mapsto(\psi+U\psi^*)/2$ onto it is smooth~\cite{Nakahara2003}. The columns $Ve_j$ of a Takagi factor form a frame of $E_U$\new{, which} need not \new{be} eigenvectors of $U$ and may mix the bands, \new{so that they can} stay smooth at the cones. Two Takagi factors of the same $U$ differ by $V'=VO$ with $O=V^\dagger V'$ unitary and $OO^T=V^\dagger UV^*=1$, hence real orthogonal~\cite{HornJohnson2013,Dai2021}. For $\det U=1$ we choose $\det V=1$, so $E_U$ is oriented and
\begin{equation}
  w_1(E_U)=0,\qquad
  \nu_{\rm SW}(U)=\langle w_2(E_U),[T^2]\rangle\in\mathbb Z_2.
  \label{eq:swdefinitionproof}
\end{equation}
The second Stiefel--Whitney number is an obstruction to a smooth periodic real frame~\cite{Nakahara2003,Dai2021}. For $N\geq3$ it is the complete obstruction on the torus; for $N=2$ it is only the parity of the integer Euler number, so $\nu_{\rm SW}=0$ need not imply that a global frame exists. If a frame is smooth except at isolated points, around each of which it rotates, relative to a frame regular at that point, by a whole number of turns within a plane, then $\nu_{\rm SW}$ is the total number of turns modulo two~\new{\cite{DavisKirk2001}}: for $N\geq3$ two turns can be undone continuously while one turn cannot.\footnote{On an oriented bundle $w_2$ is the obstruction to lifting the $SO(N)$ transition functions $O_{ij}$ to $\mathrm{Spin}(N)$: with lifts $s_{ij}$, $s_{ij}s_{jk}s_{ki}=(-1)^{c_{ijk}}$ on triple overlaps, and $w_2=[c]$~\cite{Nakahara2003}. A rotation by $\theta$ in the plane of $e_1,e_2$ lifts to $\cos\frac\theta2+e_1e_2\sin\frac\theta2$, which is $-1$ after one turn and $+1$ after two, so one turn is the nontrivial element of $\pi_1(SO(N))=\mathbb Z_2$ for $N\geq3$~\cite{Hatcher2002}.}

\subsection{The theorem and its proof}\label{sec:allwalltheorem}
\new{We now prove that the number of cones of every pair has the parity of $\nu_{\rm SW}$, Eq.~\eqref{eq:swallwalls}, which is Eq.~\eqref{eq:allwall} of the Letter. The strategy is to build, for a chosen pair $g$, a real frame of $E_U$ from the matrix logarithm of $U$ with its branch cut in the gap of that pair. This frame is smooth everywhere except at the cones of pair $g$, around each of which it turns once. Since $\nu_{\rm SW}$ counts these turns modulo two (Sec.~\ref{sec:eigenframecontrast}), the number of cones of pair $g$ has the parity $\nu_{\rm SW}$, for every $g$.
The proof needs two conventions, a normalized determinant and a global labeling of the bands.} We assume $\det U=1$\new{, which is no restriction: if} $\det U=e^{\ii\varphi}$ with a smooth periodic phase $\varphi$, the deformation $e^{-\ii r\varphi/N}U$, $0\leq r\leq1$, preserves Eq.~\eqref{eq:SMreal} and all degeneracies, so the theorem applies to the normalized operator. The deformation shifts the quasienergies of the cones, and we do not use it where a specific reference gap matters. For a drive generated by Bloch Hamiltonians the phase always exists, since $\det U(\bm k)=\exp[-\ii\int_0^Tdt\,\tr H(\bm k,t)]$~\cite{HornJohnson2013}.

On the quasienergy circle no band is lowest, so the band labels, and with them the pairs, need a global convention. For $\det U=1$ we list the quasienergies in increasing order once around the circle with zero sum,
\begin{equation}
  \varepsilon_1\leq\varepsilon_2\leq\cdots\leq\varepsilon_N\leq\varepsilon_1+2\pi,\qquad
  \sum_{a=1}^N\varepsilon_a=0,
  \label{eq:alcove}
\end{equation}
which labels the bands continuously over the Brillouin torus. Pair $g$ is degenerate where $\varepsilon_g=\varepsilon_{g+1}$, and pair $0$ where $\varepsilon_N=\varepsilon_1+2\pi$. The ordered quasienergies form the fundamental alcove of the affine Weyl group of $SU(N)$, whose faces are these degeneracies~\cite{Gomi2020}. \new{At each $\bm k$ we} write $U=O\,\diag(e^{-\ii\varepsilon_1},\ldots,e^{-\ii\varepsilon_N})\,O^T$ with \new{a} real eigenbasis $O\in SO(N)$ chosen above.
Let $U:T^2\to SU(N)$, $N\geq2$, be smooth and symmetric, with only simple Dirac cones, at which the two real splitting coefficients vanish transversely, and let $\mathcal N_g$ be the set of cones of pair $g$, so that $\#\mathcal N_g=n_g$. We claim that every pair has a number of cones with the parity of $\nu_{\rm SW}$,
\begin{equation}
  \#\mathcal N_g\equiv\nu_{\rm SW}(U)\pmod2\qquad\text{for every }g.
  \label{eq:swallwalls}
\end{equation}
Nongeneric families are covered after a small symmetric perturbation (Sec.~\ref{sec:topology}), with $\#\mathcal N_g$ the number of resolved cones.

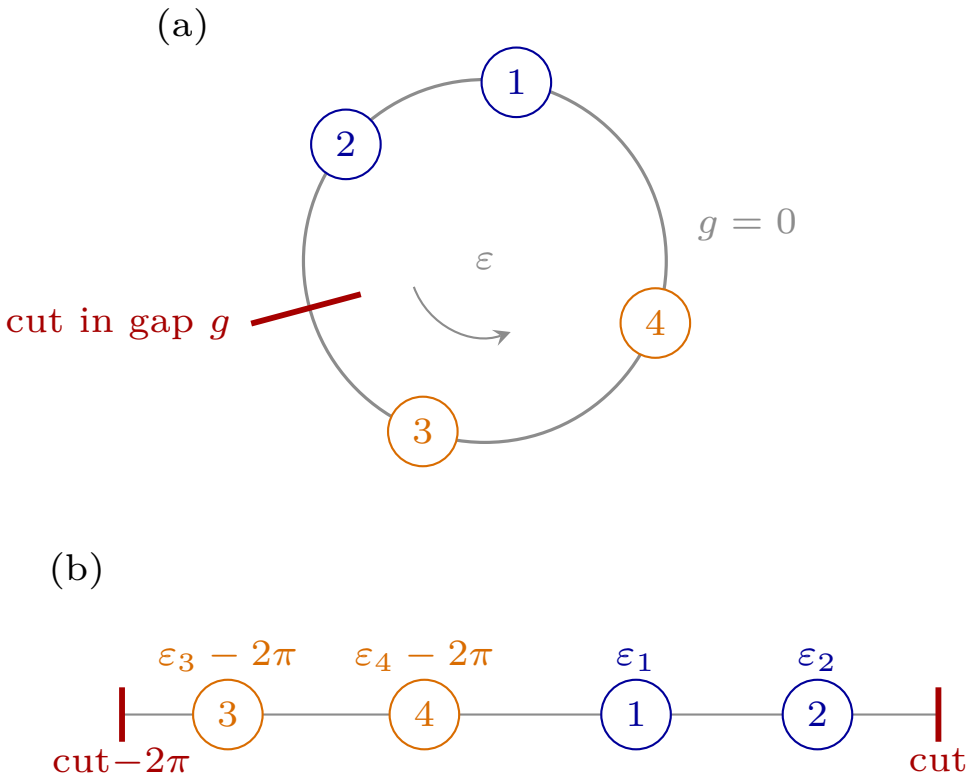
\begin{figure}[!htb]
\centering
\begin{tikzpicture}[font=\scriptsize,
  band/.style={circle,draw=#1,text=#1,fill=white,minimum size=4.6mm,inner sep=0pt},
  band/.default=black!80]
  \begin{scope}
    \node at (-2.0,1.55) {(a)};
    \draw[black!45,line width=0.6pt] (0,0) circle (1.2);
    \node[band=blue!60!black] at (80:1.2) {1};
    \node[band=blue!60!black] at (140:1.2) {2};
    \node[band=orange!85!black] at (250:1.2) {3};
    \node[band=orange!85!black] at (340:1.2) {4};
    \draw[red!65!black,line width=1.1pt] (195:0.85)--(195:1.6);
    \node[red!65!black,anchor=east] at (195:1.62) {cut in gap $g$};
    \node[black!45] at (8:1.75) {$g=0$};
    \draw[-stealth,black!45] (200:0.5) arc[start angle=200,end angle=290,radius=0.5];
    \node[black!45] at (0,0) {$\varepsilon$};
  \end{scope}
  \begin{scope}[yshift=-3.0cm,xshift=-2.4cm]
    \node at (-0.3,0.95) {(b)};
    \draw[black!45] (0,0)--(5.4,0);
    \draw[red!65!black,line width=1.1pt] (0,-0.18)--(0,0.18);
    \draw[red!65!black,line width=1.1pt] (5.4,-0.18)--(5.4,0.18);
    \node[red!65!black,below=3pt] at (0,0) {cut$-2\pi$};
    \node[red!65!black,below=3pt] at (5.4,0) {cut};
    \node[band=orange!85!black] at (0.7,0) {3};
    \node[band=orange!85!black] at (2.0,0) {4};
    \node[band=blue!60!black] at (3.4,0) {1};
    \node[band=blue!60!black] at (4.6,0) {2};
    \node[orange!85!black,above=5pt] at (0.7,0) {$\varepsilon_3-2\pi$};
    \node[orange!85!black,above=5pt] at (2.0,0) {$\varepsilon_4-2\pi$};
    \node[blue!60!black,above=5pt] at (3.4,0) {$\varepsilon_1$};
    \node[blue!60!black,above=5pt] at (4.6,0) {$\varepsilon_2$};
  \end{scope}
\end{tikzpicture}
\caption{\textbf{Branch cut in the gap of pair $g$.} Example $N=4$, $g=2$. (a) The quasienergies $\varepsilon_a$ of Eq.~\eqref{eq:alcove} on the quasienergy circle, with the cut (red) in the gap between bands $g$ and $g+1$. (b) The lifted quasienergies $\ell^{(g)}_a$ of Eq.~\eqref{eq:logliftsproof} on the real line. Bands $a\le g$ (blue) keep $\varepsilon_a$, bands $a>g$ (orange) are shifted by $-2\pi$, and the two ends of the interval of length $2\pi$ are identified at the cut. The Floquet Hamiltonian $H_g$ is discontinuous only where two quasienergies on opposite sides of the cut coincide, at the cones of pair $g$.}
\label{fig:sm:branchcut}
\end{figure}
\begin{figure*}[!htb]
\centering
\resizebox{0.72\textwidth}{!}{\input{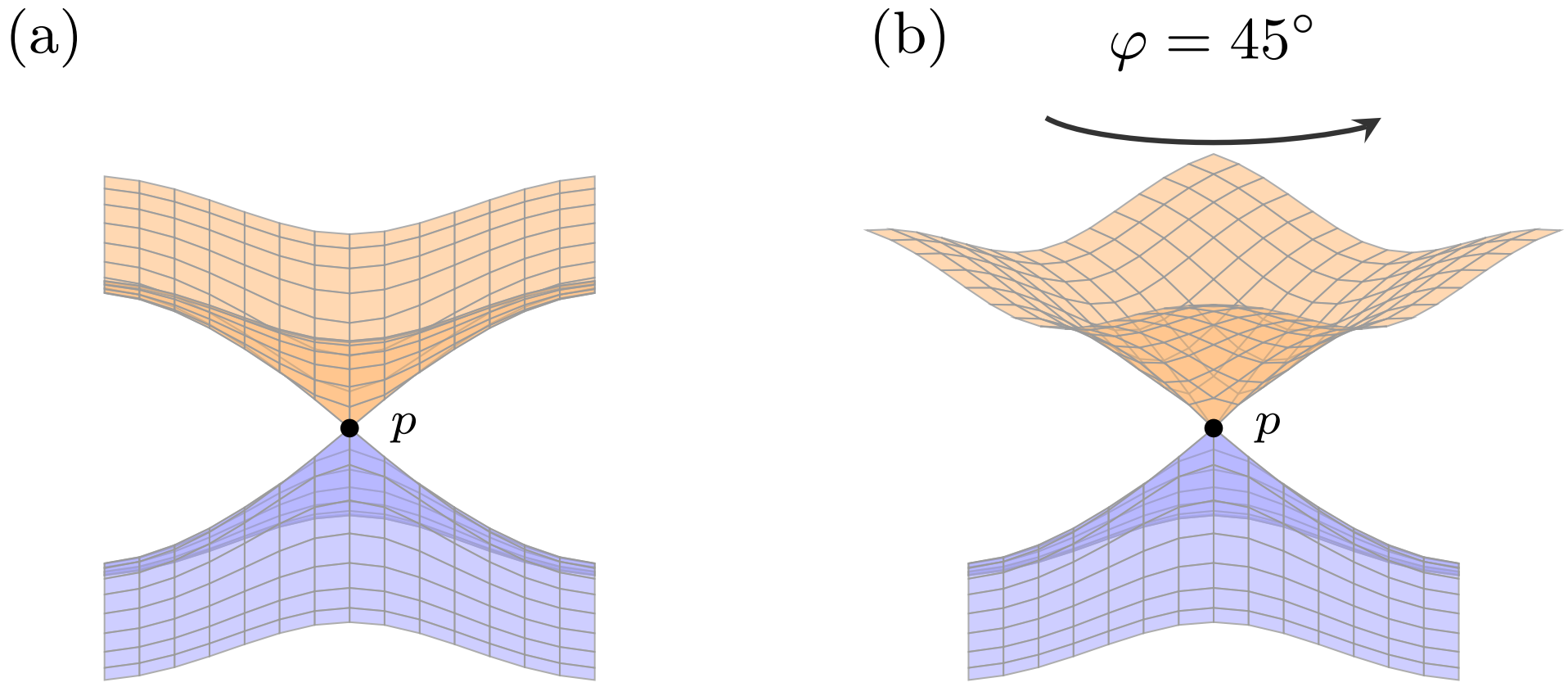}}
\caption{\new{\textbf{Turning of the upper band around a cone (schematic).} (a) Two bands touching at a Dirac cone $p$, with the branch cut in their gap. (b) Near $p$, the frame of Eq.~\eqref{eq:globaltakagiproof} is $V_g=V_{\rm loc}\,e^{\ii\pi P_+}$, and the relative frame $F_0(\id_2-2P_+)=R(\varphi)$ is the rotation by the azimuth $\varphi$ around $p$, drawn as a turn of the upper sheet, here by $\varphi=45^\circ$; one loop around $p$ gives one full turn.}}
\label{fig:sm:coneturn}
\end{figure*}

We prove Eq.~\eqref{eq:swallwalls} for a pair $g$ of our choice. Wherever the gap of pair $g$ is open, we place the branch cut in it, allowing its position to vary with momentum, and lift the ordered quasienergies of Eq.~\eqref{eq:alcove} into the interval of length $2\pi$ that ends at the cut (Fig.~\ref{fig:sm:branchcut}),
\begin{equation}
  \ell^{(g)}_a=\begin{cases}
    \varepsilon_a,&a\leq g,\\
    \varepsilon_a-2\pi,&a>g.
  \end{cases}
  \label{eq:logliftsproof}
\end{equation}
With the real orthogonal eigenbasis $O$ of $U$ we define the Floquet Hamiltonian $H_g$ and its half-period evolution $V_g$,
\begin{equation}
  H_g=O\,\diag(\ell^{(g)}_1,\ldots,\ell^{(g)}_N)O^T,
  \qquad V_g=e^{-\ii H_g/2}.
  \label{eq:globaltakagiproof}
\end{equation}
Unlike the reference cut used to define a gap winding in Sec.~\ref{sec:windings}, this cut need not be one constant quasienergy throughout the Brillouin torus. \new{Its} position within the chosen band gap does not change the lifts in Eq.~\eqref{eq:logliftsproof}\new{, and $H_g$ does not depend on the choice of $O$ wherever the gap of pair $g$ is open, since degenerate bands then receive equal lifts}. The operator $H_g$ is real symmetric, so $V_gV_g^T=e^{-\ii H_g}=U$, and the columns of $V_g$ form a real frame of $E_U$. The frame is smooth wherever the gap of pair $g$ is open,\footnote{Near any such momentum a constant cut can be placed in the gap, and $H_g$ is locally a holomorphic function of $U$. These local definitions agree because they give the same lifts, so $H_g$ is smooth also where other pairs are degenerate.} also at the cones of the other pairs, where both touching quasienergies lie on the same side of the cut. Since $\det V_g=e^{-\ii\tr H_g/2}=(-1)^{N-g}$ is constant, a constant reflection makes it oriented where needed\new{, so that the frame fails} only at the cones of pair $g$. Near such a cone $p$, the operator $U=e^{-\ii H_{\rm loc}}$ has a smooth local Floquet Hamiltonian whose exact block on the two touching states is
\begin{equation}
  H_{\rm loc}=h_0\id_2+d_z\sigma_z+d_x\sigma_x,\qquad
  \det\frac{\partial(d_z,d_x)}{\partial(q_x,q_y)}\bigg|_p\neq0,
  \label{eq:localdiracproof}
\end{equation}
with $\bm q$ the momentum measured from $p$ and $d_z,d_x$ smooth functions that vanish at $p$. The nonvanishing Jacobian states that the cone is simple, so the unit vector $\widehat{\bm d}=(d_z,d_x)/|\bm d|$ winds once around the origin as $\bm q$ goes once around $p$. We choose $H_{\rm loc}$ equal to $H_g$ on all other states, keep the lift \new{$\varepsilon_g$ of band $g$, and raise that of band $g+1$ from $\varepsilon_{g+1}-2\pi$ to $\varepsilon_{g+1}$}. For $g=0$ the lower state is band $N$ at $\varepsilon_N-2\pi$, and the upper is band $1$, raised from $\varepsilon_1-2\pi$ to $\varepsilon_1$. Thus $H_g=H_{\rm loc}-2\pi P_+$, where $P_+=\tfrac12(\id_2+\widehat{\bm d}\cdot\bm\sigma)$ is the projector onto the upper state of $H_{\rm loc}$. In the two-state block,
\begin{equation}
  V_g=V_{\rm loc}\,e^{\ii\pi P_+}=V_{\rm loc}\,(\id_2-2P_+),\qquad \id_2-2P_+=-\widehat{\bm d}\cdot\bm\sigma ,
\end{equation}
with the regular local frame $V_{\rm loc}=e^{-\ii H_{\rm loc}/2}$. \new{Since} the relative matrix $\id_2-2P_+$ is a reflection\new{, c}hoosing both frames with the same orientation multiplies it by a constant reflection \new{and turns} it into a proper rotation\new{, which turns the frame of the upper band relative to the lower one as one goes around the cone (Fig.~\ref{fig:sm:coneturn})}. After a smooth deformation to $\widehat{\bm d}=(\cos\varphi,\sin\varphi)$, one choice is
\begin{equation*}
 F_0=\diag(-1,1),\qquad
 F_0(\id_2-2P_+)=\begin{pmatrix}\cos\varphi&\sin\varphi\\-\sin\varphi&\cos\varphi\end{pmatrix}.
\end{equation*}
\new{The rotation angle is $\varphi$, twice the angle $\varphi/2$ of the upper eigenvector, so that the rotation makes one full turn while the eigenvector turns by $\pi$,} in a direction set by the vortex charge of the cone and the chosen orientation, which does not affect its parity (Sec.~\ref{sec:eigenframecontrast}). Since $\nu_{\rm SW}$ is the total number of turns modulo two, each cone of pair $g$ contributes one and $\nu_{\rm SW}\equiv\#\mathcal N_g\bmod2$, which proves Eq.~\eqref{eq:swallwalls}.

\subsection{Scope, classification, and the chiral two-band case}\label{sec:classification}\label{sec:chiralrelation}
\new{This subsection collects what the theorem implies beyond the parity, which the Letter uses in three places: that $\nu_{\rm SW}$ is the only invariant of symmetric unitaries for $N\geq3$ and is stable, how the two-band case reduces to the chiral relation of Ref.~\cite{BesshoSato2021}, and why three bands are the minimum for a parent of strictly finite range.}
For $N\geq3$ the symmetric unitaries \new{with unit determinant} on the torus fall into exactly two homotopy classes, distinguished by $\nu_{\rm SW}$; for $N=2$ an integer degree remains, whose parity is $\nu_{\rm SW}$.\footnote{Symmetric unitaries are maps into $X_N=SU(N)/SO(N)$~\cite{Dai2021}. The homotopy sequence of $SO(N)\to SU(N)\to X_N$ gives $\pi_2(X_2)=\mathbb Z$ and $\pi_2(X_N)=\pi_1(SO(N))=\mathbb Z_2$ for $N\geq3$~\cite{Hatcher2002}; since $X_N$ is simply connected, obstruction theory on $T^2$ gives $[T^2,X_N]\cong H^2(T^2;\pi_2(X_N))$, which is $H^2(T^2;\mathbb Z_2)$ for $N\geq3$ and the integer degree for $N=2$, where $X_2\simeq S^2$~\cite{Hatcher2002}.} 

\new{Adding $N'$ uncoupled orbitals, $U\mapsto U\oplus U_0$ with a constant symmetric $N'\times N'$ unitary $U_0$, adds the product bundle $T^2\times\mathbb R^{N'}$ to the real bundle, $E_{U\oplus U_0}=E_U\oplus(T^2\times\mathbb R^{N'})$, since $U_0$ has a constant Takagi factor. The Whitney product formula $w(E\oplus F)=w(E)\,w(F)$ for the total Stiefel--Whitney class $w=1+w_1+w_2$, with $w(T^2\times\mathbb R^{N'})=1$ for the product bundle, gives $w_2(E_U\oplus(T^2\times\mathbb R^{N'}))=w_2(E_U)$~\cite{Nakahara2003}, that is,
\begin{equation}
 \nu_{\rm SW}(U\oplus U_0)=\nu_{\rm SW}(U).
 \label{eq:stability}
\end{equation}
Since the added orbitals are uncoupled, their flat bands are degenerate with the other bands along lines. A weak coupling between the added and the original orbitals that preserves $\Theta$ opens these lines \new{except possibly at isolated Dirac cones}, because a twofold degeneracy of a symmetric unitary has codimension two. As this coupling does not change $\nu_{\rm SW}$, Eq.~\eqref{eq:swallwalls} then gives every pair of the coupled unitary the parity $\nu_{\rm SW}$. The cone parity is therefore stable under adding trivial orbitals, unlike fragile and delicate topology~\cite{BouhonFragile2020,Nelson2022}. We use Eq.~\eqref{eq:stability} for the odd-band models of Sec.~\ref{sec:odd}, whose real bundle is that of the two-band unitary plus a product bundle, and the same product formula gives $\nu_{\rm SW}=1$ for the kagome drive in Sec.~\ref{sec:kagome}.}
The number $\nu_{\rm SW}$ is \new{also} unchanged by a congruence $U=AMA^T$ with a unitary, possibly momentum-dependent, $A$ and a symmetric unitary $M$, since $A^TA^*=\id$ gives
\begin{equation}
 U(A\psi)^*=AMA^TA^*\psi^*=A\,M\psi^* ,
 \label{eq:congruencebundle}
\end{equation}
so that $\psi$ satisfies the reality condition of $M$ if and only if $A\psi$ satisfies that of $U$, multiplication by $A$ maps $E_M$ onto $E_U$, and $\nu_{\rm SW}(U)=\nu_{\rm SW}(M)$~\cite{Nakahara2003}.
The theorem needs two momentum dimensions; in higher dimensions the degeneracies of a pair form nodal submanifolds. It constrains the parity of the cones of each pair and, under the hypotheses of Sec.~\ref{sec:responsejump}, the winding changes across the parent, but not the signs of individual cones or the absolute windings, which require the half-space operator (Sec.~\ref{sec:fredholm}).

For two bands the theorem connects to the chiral Floquet operators of Ref.~\cite{BesshoSato2021}. A symmetric unitary with $\det U=1$ has no $\sigma_y$ component, since $\sigma_y$ is the only antisymmetric Pauli matrix, so
\begin{equation*}
  U=\frac{d_0-\ii d_1\sigma_z-\ii d_2\sigma_x}{\bar d_0},\qquad \bar d_0^2=d_0^2+d_1^2+d_2^2,
\end{equation*}
with real functions $d_{0,1,2}(\bm k)$. The two bands touch where $d_1=d_2=0$, at $\varepsilon=0$ where $d_0>0$ and at $\varepsilon=\pi$ where $d_0<0$. Such a $U$ obeys the chiral relation $\sigma_yU\sigma_y=U^{-1}$, and conversely this relation removes the $\sigma_y$ component, so for $N=2$ \new{Eq.~\eqref{eq:SMreal}} and the chiral symmetry are the same condition. The chiral relation makes
\begin{equation*}
  H_\chi=\sigma_yU=\frac{d_1\sigma_x+d_0\sigma_y-d_2\sigma_z}{\bar d_0}
\end{equation*}
Hermitian with $H_\chi^2=\id$: a two-band Hamiltonian with flat bands at $\pm1$, whose Chern number $C(H_\chi)$ is, up to sign, the number of times the unit vector $(d_0,d_1,d_2)/\bar d_0$ covers the sphere~\cite{AvronSeilerSimon1983}. By Eq.~\eqref{eq:degree}, this covering number is half the sum of the vortex charges $\nu_p$ of $d_1+\ii d_2$ at the cones, weighted by $\sgn d_0(p)=\pm1$ at $\varepsilon=0$ and $\pi$. The vortex charges of a function on the torus add up to zero, so $C(H_\chi)$ equals the net vortex charge of the cones at $\varepsilon=0$ and minus that at $\varepsilon=\pi$, up to a common sign. This is the relation of Ref.~\cite{BesshoSato2021} between the bulk invariant of a chiral Floquet operator and its nodes at $\varepsilon=0$ and $\pi$. Moreover, the real bundle $E_U$ is an oriented plane bundle whose Euler number is the same covering number up to sign, because the map $\bm k\mapsto U(\bm k)$ goes through the sphere of symmetric $SU(2)$ matrices, over which $E_U$ is the Hopf bundle~\cite{Hatcher2002,Nakahara2003}. Hence
\begin{equation}
  \nu_{\rm SW}=C(H_\chi)\bmod2 .
\end{equation}
Each cone carries a vortex charge $\pm1$, so the number of cones at $\varepsilon=0$ has the parity of their net charge, that is, of $C(H_\chi)$: for $N=2$, Eq.~\eqref{eq:allwall} is the parity of the relation of Ref.~\cite{BesshoSato2021}. \new{That for $N=2$ the number $\nu_{\rm SW}$ is only the parity of the Euler number, as stated in the Letter, is seen by doubling} the momentum of the two-band unitary of Sec.~\ref{sec:seed}, $u_0(2k_x,k_y)$, \new{which} makes the unit vector cover the sphere twice, so $|C(H_\chi)|=2$, with two cones in each gap: the Euler number $2$ excludes a global real frame, but $\nu_{\rm SW}=0$, and the parity rule only requires an even number of cones per gap.

\new{Compared with Ref.~\cite{BesshoSato2021}, the theorem differs in three respects: its symmetry acts at fixed momentum, whereas the antiunitary classes of Ref.~\cite{BesshoSato2021} reverse the momentum; for $N\geq3$ its invariant is $w_2$ of the full bundle, which is unchanged by adding trivial orbitals; and it constrains every neighboring pair of bands, whereas the chiral relation concerns only the quasienergies $0$ and $\pi$, which a chiral symmetry maps to themselves. The last difference appears already for $N=2$, where the only terms} that preserve \new{Eq.~\eqref{eq:SMreal}} but break the chiral symmetry are scalar phases, $U\mapsto e^{-\ii\varphi(\bm k)}U$, generated for instance by a sublattice-independent hopping pulse. Then $\sigma_yU\sigma_y=e^{-2\ii\varphi}U^{-1}$, which no constant chiral operator satisfies for nonconstant $\varphi$. The cones stay at their momenta but move to the quasienergies $\varphi(p_0)$ and $\pi+\varphi(p_\pi)$, away from $0$ and $\pi$, and each pair still has one cone. \new{Unlike the two-band model, the odd-band models, including $U_{N=3}$ of the Letter, and the kagome model have no chiral symmetry, since for more bands a chiral symmetry would make $\tr U$ real up to a constant phase, whereas $\tr U=e^{\ii k_y}$ at $k_x=0$ for the odd-band models and $\tr U_{\rm kag}=(z_1+z_2+z_3)/3$ equals $1$ at $k_1=k_2=0$ and $e^{2\pi\ii/3}$ at $k_1=k_2=2\pi/3$.} The even-band roots of Sec.~\ref{sec:even} do keep a chiral symmetry, $\mathcal S_{2M}\mathcal C_M[u_0]\mathcal S_{2M}=\mathcal C_M[u_0]^{-1}$ with $\mathcal S_{2M}=\mathcal R\otimes\sigma_y$ and $\mathcal R\ket j=\ket{M-1-j}$, but the theorem also covers their deformations that break it while preserving Eq.~\eqref{eq:SMreal}.

\new{Under the assumption of a momentum-independent \new{symmetry $\Theta$}, we show in three steps that a cyclic Floquet metal whose stroboscopic operator has strictly finite range needs at least three bands, so that the three-band kagome drive of Sec.~\ref{sec:kagome} is minimal.}
\new{First, finite range makes $\det U$ a monomial, which is constant for every Hamiltonian drive, so that the normalization $\det U=1$ of the theorem keeps the range:} finite range means that the Bloch matrix is a finite Fourier sum, $U(\bm k)=\sum_{\bm n}U_{\bm n}e^{\ii\bm n\cdot\bm k}$ over finitely many lattice vectors $\bm n$, with the hopping matrices $U_{\bm n}$\new{, a form that the constant basis change to $U^T=U$ preserves}. Its determinant is then also a finite Fourier sum, $\det U=\sum_{\bm n\in S}c_{\bm n}e^{\ii\bm n\cdot\bm k}$ with nonzero coefficients on a finite set $S$, and since $U$ is unitary,
\begin{equation}
 |\det U|^2=\sum_{\bm n,\bm n'\in S}c_{\bm n}c_{\bm n'}^*\,e^{\ii(\bm n-\bm n')\cdot\bm k}=1 .
 \label{eq:detmonomial}
\end{equation}
We choose a direction in the plane along which the vectors of $S$ have distinct projections and let $\bm n_+$ and $\bm n_-$ be those with the largest and the smallest projection. The Fourier component $e^{\ii(\bm n_+-\bm n_-)\cdot\bm k}$ then arises in Eq.~\eqref{eq:detmonomial} only from the pair $(\bm n_+,\bm n_-)$, with the nonzero coefficient $c_{\bm n_+}c_{\bm n_-}^*$, whereas the right-hand side contains only the constant component, so that $\bm n_+=\bm n_-$, the set $S$ has a single element, and $\det U=c\,e^{\ii\bm n\cdot\bm k}$. A determinant without winding around either cycle, as for every Hamiltonian drive, is therefore constant and becomes $\det U=1$ after a constant phase, again without changing the range.
\new{Second, for $N=2$ finite range forces $\nu_{\rm SW}=0$: by the chiral relation above,} $H_\chi=\sigma_yU$ is \new{then} a finite-range Hermitian operator with exactly flat bands at $\pm1$. An exactly flat band of a strictly local tight-binding Hamiltonian has zero Chern number~\cite{ChenFlat2014}, so $\nu_{\rm SW}=C(H_\chi)\bmod2=0$.
\new{Third, a cyclic Floquet metal of finite range therefore needs $N\geq3$, and the kagome drive, whose stroboscopic operator has finite range, attains this bound.} The bound restricts the range of the stroboscopic operator and not that of the driving Hamiltonian, since the evolution under a finite-range Hamiltonian generally has tails of unbounded range, and the two-pulse models of Sec.~\ref{sec:quench} indeed realize two-band cyclic Floquet metals whose stroboscopic operators are exponentially local but not of finite range.

\section{Cyclic Floquet metals for every band number}\label{sec:constructions}
\begin{figure}[t]
\centering
\begin{tabular}{@{}c@{\hspace{1.5em}}c@{}}
\raisebox{-.5\height}{
\begin{tikzpicture}[font=\small,
  sec/.style={rectangle,rounded corners=2pt,draw=black!75,thick,fill=white,minimum width=8mm,minimum height=6mm,inner sep=1pt},
  orb/.style={circle,draw=black!75,thick,fill=white,minimum size=5.5mm,inner sep=0pt,font=\scriptsize}]
\begin{scope}
  \node at (-1.9,1.75) {(a)};
  \foreach \j/\lab in {0/0,1/1,2/2,3/{M\!-\!1}}{
    \node[sec] (s\j) at ({90-\j*90}:1.25) {$\lab$};}
  \draw[-stealth,thick,black!60] (s0) to[bend left=25] node[midway,above right,font=\scriptsize]{$\id_2$} (s1);
  \draw[-stealth,thick,black!60] (s1) to[bend left=25] node[midway,below right,font=\scriptsize]{$\id_2$} (s2);
  \draw[-stealth,thick,black!60,dotted] (s2) to[bend left=25] (s3);
  \draw[-stealth,thick,red!70!black] (s3) to[bend left=25] node[midway,above left,font=\scriptsize,text=red!70!black]{$u$} (s0);
  \node[font=\scriptsize,text=black!70] at (0,-2.05) {$\mathcal C_M[u]$, $N=2M$};
\end{scope}
\begin{scope}[xshift=4.3cm]
  \node at (-1.7,1.75) {(b)};
  \foreach \l in {1,...,4}{\node[orb] (o\l) at (-1.0,{1.35-(\l-1)*0.62}) {\l};}
  \node[font=\scriptsize] at (-1.0,-1.25) {$\vdots$};
  \draw[decorate,decoration={brace,amplitude=4pt},thick,black!60] (-0.62,1.55)--(-0.62,-1.45);
  \node[font=\scriptsize] (w) at (-0.2,0.05) {$w$};
  \node[sec,draw=red!70!black] (u) at (0.85,0.05) {$u_0$};
  \node[orb] (oN) at (1.85,0.05) {$N$};
  \draw[thick,red!70!black] (w)--(u)--(oN);
  \node[font=\scriptsize,text=black!70,align=center] at (0.4,-2.05) {rank-one coupling, odd $N$};
\end{scope}
\end{tikzpicture}}&\raisebox{-.5\height}{
\begin{tikzpicture}[font=\scriptsize,x=5.6cm,y=1.5cm]
  \draw[black!45] (0,-1)--(1,-1) (0,1)--(1,1);
  \draw[black!45,dashed] (0,0)--(1,0);
  \draw[black!75] (0,-1.15)--(0,1.15);
  \draw[black!75] (1,-1.15)--(1,1.15);
  \foreach \t/\lab in {0/0,0.3333/{2\pi/3},0.6667/{4\pi/3},1/{2\pi}}{
    \draw[black!45] (\t,-1.15)--(\t,-1.07);
    \node[below] at (\t,-1.15) {$\lab$};}
  \node[below] at (0.5,-1.45) {$k_y$};
  \foreach \e/\lab in {-1/{-\pi},0/0,1/{\pi}}{\node[left] at (0,\e) {$\lab$};}
  \node[left] at (-0.07,1.45) {$\varepsilon$};
  \node[font=\small] at (-0.12,1.75) {(c)};
  \draw[orange!85!black,thick] (0,0)--(1,1);
  \draw[orange!85!black,thick] (0,-1)--(1,0);
  \draw[blue!60!black,thick] (0,0)--(0.5,-1);
  \draw[blue!60!black,thick] (0.5,1)--(1,0);
  \foreach \t/\e in {0/0,0.3333/-0.6667,0.6667/0.6667,1/0}{
    \fill[red!65!black] (\t,\e) circle (1.6pt);}
  \node[red!65!black,font=\scriptsize,anchor=west] at (0.0,0.28) {$j=0$};
  \node[red!65!black,font=\scriptsize,anchor=east] at (0.3,-0.9) {$j=1$};
  \node[red!65!black,font=\scriptsize,anchor=west] at (0.70,0.88) {$j=2$};
  \node[blue!60!black,anchor=west] at (0.80,0.45) {slope $-1$};
  \node[orange!85!black,anchor=west] at (0.12,0.72) {slope $1/L$};
\end{tikzpicture}}
\end{tabular}
\caption{\textbf{Constructions for every band number.} (a) For $N=2M$, the cyclic root $\mathcal C_M[u]$ of Eq.~\eqref{eq:companion} passes each two-band sector to the next with the identity, and the two-band unitary $u$ acts on the link that closes the cycle. (b) For odd $N$, the two-band unitary $u_0$ couples orbital $N$ to the equal-weight combination $w$ of the other $L=N-1$ orbitals, Eq.~\eqref{eq:oddfactor}. (c) Spectrum of the odd-$N$ model on the cut $k_x=0$, schematically for $N=3$: the eigenvalue $e^{\ii k_y}$ (blue, slope $-1$) crosses the $L$ roots of $e^{-\ii k_y}$ (orange, slope $1/L$) at the $N$ cones of Eq.~\eqref{eq:oddnodes} (red), one in every gap.}
\label{fig:sm:constructions}\label{fig:sm:oddcut}
\end{figure}
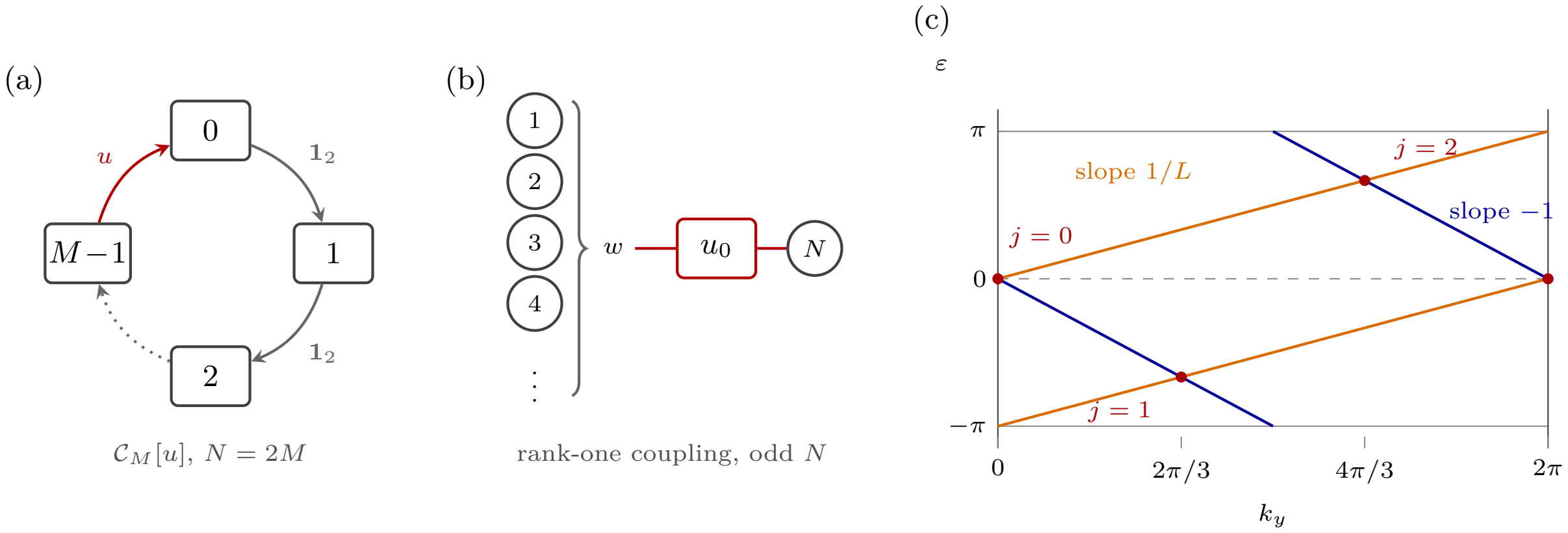

We now construct, for every $N\geq2$, a Bloch unitary with $\nu_{\rm SW}=1$ and exactly one Dirac cone between each pair of neighboring bands, the minimal configuration allowed by the theorem, from cyclic roots of a two-band unitary for even $N$ and from a rank-one coupling for odd $N$ (Fig.~\ref{fig:sm:constructions}).

\subsection{The two-band unitary}\label{sec:seed}
\new{We first establish the two properties of the two-band unitary that all constructions use: it has one cone in each of its two gaps, and $\nu_{\rm SW}=1$.} Both constructions start from the two-band unitary $u_m=U_{N=2}$ of Eq.~\eqref{eq:mainseed} of the Letter, with a parameter $\alpha$ and a mass $m$ that is either uniform, $m=\mu$, or one of the profiles $m(k_y)$ of Sec.~\ref{sec:massjunctions},
\begin{equation}
 \begin{gathered}
 u_m=\frac{d_0\id-\ii(d_1\sigma_z+d_2\sigma_x+m\sigma_y)}{\bar d}
 =\begin{pmatrix}p&r_+\\r_-&q\end{pmatrix},\qquad
 \bar d^2=\bar d_0^2+m^2,\quad \bar d_0^2=d_0^2+d_1^2+d_2^2,\\
 d_0=\cos k_y,\qquad d_1=\sin k_y+\alpha(1-\cos k_x),\qquad d_2=\sin k_x ,
 \end{gathered}
 \label{eq:seed}
\end{equation}
so $p=(d_0-\ii d_1)/\bar d$, $q=(d_0+\ii d_1)/\bar d$, and $r_\pm=(\mp m-\ii d_2)/\bar d$. At $m=0$, $u_m$ is symmetric, $u_0^T=u_0$, since $\sigma_z$ and $\sigma_x$ are symmetric; the antisymmetric mass term $\sigma_y$ breaks Eq.~\eqref{eq:SMreal}. The unitary $u_m$ is smooth where $\bar d\neq0$, and
\begin{equation}
 \min_{\bm k}\bar d_0=
 \begin{cases}|2\alpha-1|,&0<\alpha\leq1,\\ \sqrt{2/(\alpha+1)},&\alpha>1,\end{cases}
 \label{eq:rhomin}
\end{equation}
which vanishes only at $\alpha=1/2$.\footnote{With $t=1-\cos k_x$ and $s=\sin k_y$, $\bar d_0^2=1+2t(1+\alpha s)+(\alpha^2-1)t^2$ is smallest at $s=-1$; the remaining quadratic in $t\in[0,2]$ is concave for $\alpha<1$, with minimum $(2\alpha-1)^2$ or $1$ at the end points, and convex for $\alpha>1$, with minimum $2/(\alpha+1)$ at $t=1/(\alpha+1)$.} For every $\alpha>1/2$, which we assume throughout, $u_m$ is analytic near the real torus and therefore exponentially local in real space~\cite{Benzi2013}.

At $m=0$ the eigenvalues of $u_0$ are $e^{\mp\ii\varepsilon_s}$ with $\cos\varepsilon_s=d_0/\bar d_0$, and they coincide where $z=d_1+\ii d_2$ vanishes. For $\alpha>1/2$ this happens only at $p_0=(0,0)$ and $p_\pi=(0,\pi)$, where $d_0=\pm1$, so the two cones lie at $\varepsilon=0$ and $\pi$. There $z=\pm q_y+\ii q_x$ to linear order in the momentum $\bm q$ from the cone, so the phase of $z$ winds with vortex charges $\nu_0=-1$ and $\nu_\pi=+1$. The degree~\cite{Hatcher2002} of the unit vector $\bm n=(d_1,d_2,d_0)/\bar d_0$ follows by adding half the product of vortex charge and mass sign $d_0$ at each cone, as for the massive Dirac cones of graphene and the Haldane model~\cite{Semenoff1984,Haldane1988},
\begin{equation}
 \deg\bm n=\frac{1}{4\pi}\int_{T^2}\bm n\cdot(\partial_{k_x}\bm n\times\partial_{k_y}\bm n)\,d^2k
 =\frac12\sum_{z(p)=0}\nu_p\sgn d_0(p)=-1
 \label{eq:degree}
\end{equation}
By Eq.~\eqref{eq:rhomin} the degree is the same for all $\alpha>1/2$, and Sec.~\ref{sec:chiralrelation} gives $\nu_{\rm SW}(u_0)=1$, with one cone in each pair.

\subsection{Even band number: cyclic roots}\label{sec:even}
For $N=2M$ we build a unitary whose $M$-th power is the two-band unitary $u$, so that each band of $u$ splits into $M$ \new{bands and each of its two cones reappears in $M$ gaps, which gives one cone in every gap.} We take $M$ copies $\ket j$, $j=0,\ldots,M-1$, of the two orbitals of $u$ and couple them cyclically,
\begin{equation}
 \mathcal C_M[u]=\sum_{j=0}^{M-2}\ket{j+1}\bra j\otimes\id_2+\ket0\bra{M-1}\otimes u ,
 \label{eq:companion}
\end{equation}
which is unitary, satisfies $\mathcal C_M[u]^M=\id_M\otimes u$, and adds no spatial range. If $u\ket\phi=e^{-\ii\varepsilon}\ket\phi$, each root $\lambda_r=e^{-\ii(\varepsilon+2\pi r)/M}$, $r=0,\ldots,M-1$, has the eigenvector
\begin{equation}
 \ket{\Psi_r}=\frac{1}{\sqrt M}\sum_{j=0}^{M-1}\lambda_r^{-j}\ket j\otimes\ket\phi .
 \label{eq:rootvector}
\end{equation}
The root quasienergies of $u_0$ are $(\pm\varepsilon_s+2\pi r)/M$, and two of them coincide only at the cones of $u_0$. The cone at $p_0$ lifts to the quasienergies $\pi j/M$ with even $j$, and the cone at $p_\pi$ to those with odd $j$. Every one of the $2M$ gaps therefore has exactly one cone, with the velocities of $u_0$ divided by $M$; for $M=2$ the cones lie at $\varepsilon=0,\pi/2,\pi,3\pi/2$. \new{Explicitly, with the entries $p$, $q$, $r_\pm$ of $u_m$ in Eq.~\eqref{eq:seed}, the four-band unitary of Fig.~\ref{fig:n4overview} is
\begin{equation}
 U_{N=4}=\mathcal C_2[u_m]=\begin{pmatrix}0&0&p&r_+\\0&0&r_-&q\\1&0&0&0\\0&1&0&0\end{pmatrix},
 \label{eq:Ufour}
\end{equation}
whose square is $\id_2\otimes u_m$, and whose cones at $(0,0)$ and $(0,\pi)$ each lie in two gaps.} The root keeps the \new{symmetry: with} $\mathcal R\ket j=\ket{M-1-j}$, the antiunitary $(\mathcal R\otimes\id_2)K$ squares to one and maps $\mathcal C_M[u_0]$ to its inverse, since conjugation replaces $u_0$ by $u_0^*=u_0^\dagger$ and $\mathcal R$ reverses the cycle. After a symmetric perturbation that separates the cones sharing a momentum, the theorem gives $\nu_{\rm SW}(\mathcal C_M[u_0])=1$. Furthermore, the roots inherit the Chern numbers and the edge spectrum of $u_m$ \new{(used in Secs.~\ref{sec:mass} and \ref{sec:drivewinding})}: Eq.~\eqref{eq:rootvector} changes the Berry connection only by an exact differential~\cite{AvronSeilerSimon1983}, and every edge crossing of $u_m$ gives one crossing in each corresponding lifted gap.

\subsection{Odd band number and the three-band model}\label{sec:odd}\label{sec:n3swapbasis}
\new{Since roots give only even band numbers, for odd $N$ we embed the two-band unitary by a rank-one coupling and show that the result has $\nu_{\rm SW}=1$ and exactly one cone in each of its $N$ gaps; the three-band model of the Letter is the case $N=3$.} For odd $N\geq3$ we couple orbital $N$ through $u_0$ to an equal-weight combination of the other $L=N-1$ orbitals [Fig.~\ref{fig:sm:constructions}(b)]. \new{With the two-band unitary, the equal-weight vector, and the phases
\begin{equation}
 u_0=\begin{pmatrix}p&r\\r&q\end{pmatrix},\qquad
 v=\frac{1}{\sqrt L}\begin{pmatrix}1\\\vdots\\1\end{pmatrix},\qquad
 \Gamma=\diag\bigl(1,e^{\ii\pi/L},\ldots,e^{\ii\pi(L-1)/L}\bigr),\qquad
 w=\Gamma v,
 \label{eq:odddefs}
\end{equation}
the unitary is}
\begin{equation}
 U_N=\mathscr D\begin{pmatrix}\id_L+(p-1)vv^T&rv\\rv^T&q\end{pmatrix}\mathscr D,
 \qquad \mathscr D=\diag(\Gamma,1),
 \label{eq:oddfactor}
\end{equation}
and we require
\begin{equation}
 \alpha>\alpha_c(N)=\frac{1}{2\sin(\pi/2N)},
 \label{eq:alphabound}
\end{equation}
with $\alpha_c=1$, $1.618$, and $2.247$ for $N=3$, $5$, and $7$, growing as $N/\pi$. The central factor acts as $u_0$ on the plane of $(v,0)$ and $(0,1)$ and as the identity elsewhere\new{. With a real orthogonal $O$ that maps $e_1$ to $v$, $U_N$ is therefore a constant congruence of $u_0$ embedded in $N$ orbitals,
\begin{equation}
 U_N=\mathcal G\,\widetilde u_0\,\mathcal G^T,\qquad \mathcal G=\diag(\Gamma O,1),
 \label{eq:oddcongruence}
\end{equation}
where $\widetilde u_0$ acts as $u_0$ on orbitals $1$ and $N$ and as the identity on the others. By Eqs.~\eqref{eq:congruencebundle} and \eqref{eq:stability}, $E_{U_N}\cong E_{u_0}\oplus(T^2\times\mathbb R^{N-2})$ and $\nu_{\rm SW}(U_N)=\nu_{\rm SW}(u_0)=1$.} Since $\det U_N=\det\Gamma^2=-1$, the pair labels refer to $e^{\ii\pi/N}U_N\in SU(N)$, whereas the quasienergies below are those of $U_N$.

\new{The matrix determinant lemma for rank-one updates~\cite{HornJohnson2013}, together with
\begin{equation}
 w^T(\lambda-\Gamma^2)^{-1}w=\frac{1}{\lambda^L-1},\qquad
 \Gamma^2=\diag\bigl(1,e^{2\pi\ii/L},\ldots,e^{2\pi\ii(L-1)/L}\bigr),
\end{equation}
and $pq-r^2=1$, gives the characteristic polynomial}
\begin{equation}
 \det(\lambda-U_N)=(\lambda-q)(\lambda^L-p)-r^2 .
 \label{eq:charodd}
\end{equation}
Degeneracies require $r=0$, that is, $k_x=0$ or $\pi$: otherwise a repeated eigenvalue of the normal matrix $U_N$ would have an eigenvector $(x,0)^T$ with $w^Tx=0$ and $\Gamma^2x=\lambda x$, impossible since $\Gamma^2$ has distinct eigenvalues and all components of $w$ are nonzero. At $k_x=0$, Eq.~\eqref{eq:charodd} factorizes into the eigenvalue $q=e^{\ii k_y}$, of quasienergy $-k_y$, and the $L$ roots of $\lambda^L=e^{-\ii k_y}$, of quasienergies $(k_y+2\pi l)/L$ [Fig.~\ref{fig:sm:constructions}(c)]. They cross where $q^L=p$, that is, $e^{\ii Nk_y}=1$, which gives exactly the $N$ cones
\begin{equation}
 \bm k_j=(0,2\pi j/N),\qquad \varepsilon_j=-2\pi j/N,\qquad j=0,\ldots,N-1.
 \label{eq:oddnodes}
\end{equation}
At $k_x=\pi$ one has $q=p^*=e^{\ii\gamma}$ with\new{
\begin{equation}
 \gamma=\arg\bigl[\cos k_y+\ii(\sin k_y+2\alpha)\bigr],\qquad
 \Bigl|\gamma-\frac\pi2\Bigr|\leq\arcsin\frac{1}{2\alpha},
\end{equation}
since $\cos k_y+\ii(\sin k_y+2\alpha)$ lies on the unit circle around $2\alpha\ii$. A degeneracy would require $\gamma=2\pi j/N$, which for odd $N$ lies at least $\pi/(2N)$ away from $\pi/2$, so Eq.~\eqref{eq:alphabound} excludes it.} At $\alpha=\alpha_c$ a quadratic contact appears on $k_x=\pi$, which splits into an additional pair of cones below threshold, so the bound is sharp. Since $\sum_gn_g=N$ and every $n_g$ is odd, each pair has exactly one cone. Expanding Eq.~\eqref{eq:charodd} around $\bm k_j$ gives
\begin{equation}
 \varepsilon_\pm=-\frac{2\pi j}{N}-\frac{N-2}{2(N-1)}q_y
 \pm\sqrt{\frac{q_x^2}{N-1}+\frac{N^2q_y^2}{4(N-1)^2}}+O(|\bm q|^2),
 \label{eq:odddirac}
\end{equation}
where the tilt and the $q_y$ splitting are the mean and half the difference of the slopes $1/L$ and $-1$, and the coupling $q_x/\sqrt L$ reflects the weight of $w$ on each eigenvector of $\Gamma^2$. The tilt is smaller than the splitting, so every cone is a simple Dirac cone.

The case $N=3$ is the model of the Letter in a different orbital basis. Embedding $u_m$ on orbitals $1$ and $3$ and multiplying from the right by the exchange $P_{12}$ of orbitals $1$ and $2$ gives Eq.~\eqref{eq:mainthreeband} of the Letter,
\begin{equation}
 U_{N=3}=u_m^{(13)}P_{12}
 =\frac{1}{\bar d}\begin{pmatrix}
 0&d_0-\ii d_1&-m-\ii d_2\\
 \bar d&0&0\\
 0&m-\ii d_2&d_0+\ii d_1
 \end{pmatrix}
 =\begin{pmatrix}0&p&r_+\\1&0&0\\0&r_-&q\end{pmatrix} .
 \label{eq:Uswap}
\end{equation}
At $m=0$ the antiunitary $P_{12}K$ maps $U_{N=3}$ to its inverse. The constant unitary
\begin{equation*}
 \mathcal W=\frac{1}{\sqrt2}\begin{pmatrix}1&1&0\\\ii&-\ii&0\\0&0&\sqrt2\end{pmatrix},
 \qquad \mathcal WP_{12}\mathcal W^T=\id_3,
\end{equation*}
which is $\mathcal W=V_0^\dagger$ for $\Theta=P_{12}K$, takes $P_{12}K$ to $K$ and $U_{N=3}$ at $m=0$ to Eq.~\eqref{eq:oddfactor} with $N=3$, $\Gamma=\diag(1,\ii)$, and $v=(1,1)^T/\sqrt2$. In this basis the mass enters each of the three doublets to first order as a $\sigma_y$ term of magnitude $|m|/\sqrt2$, so that the cones take the massive Dirac form used in the Letter. \new{In the orbital basis of Eq.~\eqref{eq:Uswap}, the construction for general odd $N$ is a cyclic shift of the first $L$ orbitals with the entries of $u_m$ on the links to orbital $N$ (Sec.~\ref{sec:quench}). For $N=5$, with $\alpha>\alpha_c(5)\approx1.618$, it reads
\begin{equation}
 U_{N=5}=\begin{pmatrix}
 0&0&0&p&r_+\\
 1&0&0&0&0\\
 0&1&0&0&0\\
 0&0&1&0&0\\
 0&0&0&r_-&q
 \end{pmatrix},
 \label{eq:Ufive}
\end{equation}
which has the spectrum of Eq.~\eqref{eq:oddfactor} with $N=5$ and its five cones at $k_x=0$ and $k_y=2\pi j/5$, one in each gap.}

\section{Descendants and the antipodal rule}\label{sec:descendants}
Masses open the cones of the parents of Sec.~\ref{sec:constructions} and give gapped \new{descendants. The goal of this section is Eq.~\eqref{eq:main_response_jump} of the Letter and the phase diagrams of Fig.~\ref{fig:concept}. We define the windings that label the descendants (Sec.~\ref{sec:windings}), show that a uniform mass gives descendants with vanishing band Chern numbers (Sec.~\ref{sec:mass}), derive the phase diagrams (Sec.~\ref{sec:massjunctions}), and prove that every winding jumps by an odd integer across a parent (Sec.~\ref{sec:responsejump}).}

\subsection{Windings and Chern numbers}\label{sec:windings}
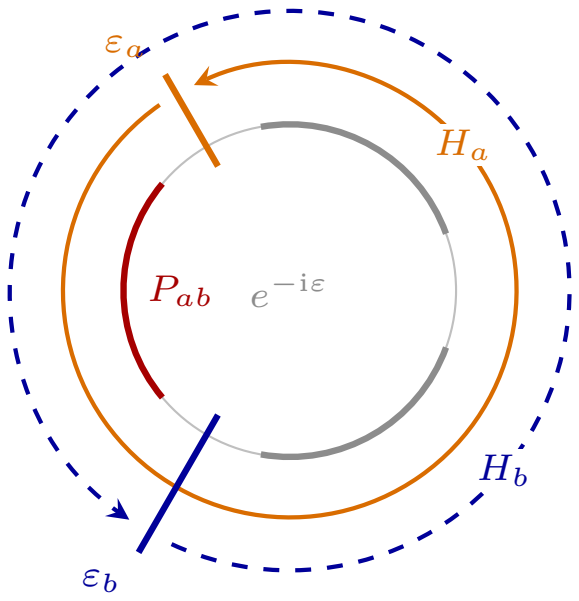
\begin{figure}[t]
\centering
\begin{tikzpicture}[font=\scriptsize]
  \def\r{1.1}
  \draw[black!25] (0,0) circle (\r);
  \draw[very thick,black!45] (20:\r) arc[start angle=20,end angle=100,radius=\r];
  \draw[very thick,red!65!black] (140:\r) arc[start angle=140,end angle=220,radius=\r];
  \draw[very thick,black!45] (260:\r) arc[start angle=260,end angle=340,radius=\r];
  \node[red!65!black] at (180:0.72) {$P_{ab}$};
  \node[black!45] at (0,0) {$e^{-\ii\varepsilon}$};
  \draw[-stealth,orange!85!black,thick] (125:1.5) arc[start angle=125,end angle=475,radius=1.5];
  \draw[-stealth,blue!60!black,thick,dashed] (245:1.85) arc[start angle=245,end angle=595,radius=1.85];
  \node[orange!85!black,fill=white,inner sep=1pt] at (40:1.5) {$H_a$};
  \node[blue!60!black,fill=white,inner sep=1pt] at (320:1.85) {$H_b$};
  \draw[orange!85!black,very thick] (120:0.95)--(120:1.65);
  \draw[blue!60!black,very thick] (240:0.95)--(240:2.0);
  \node[orange!85!black,anchor=south east] at (120:1.65) {$\varepsilon_a$};
  \node[blue!60!black,anchor=north east] at (240:2.0) {$\varepsilon_b$};
\end{tikzpicture}
\caption{\textbf{Quasienergy circle, reference cuts, and logarithm branches.} Three bands (arcs) on the circle of quasienergies $\varepsilon$, with the reference cuts $\varepsilon_a<\varepsilon_b$ in two gaps. The logarithm $H_a$ (solid arrow) has eigenvalues in $(\varepsilon_a-2\pi,\varepsilon_a)$ and $H_b$ (dashed arrow) in $(\varepsilon_b-2\pi,\varepsilon_b)$, each running once around the circle and ending at its cut. The band between the cuts, with projector $P_{ab}$, lies at the same point of the circle in both branches but is lifted by $2\pi$ more in $H_b$ than in $H_a$, which is Eq.~\eqref{eq:sm:HbHa}.}
\label{fig:sm:quasicircle}
\end{figure}

\new{The descendants are labeled by one winding per gap, the net number of chiral edge modes in that gap. We define it here and show that the windings of neighboring gaps differ by the Chern number of the band between them, Eq.~\eqref{eq:sm:windingChern}\new{, and fix the sign conventions used throughout}.} The windings are defined from the bulk Bloch evolution $U(\bm k,t)$, $0\leq t\leq1$; the equivalent definition through the half-space operator follows in Sec.~\ref{sec:fredholm}. At each $\bm k$ the drive is a path from $U(\bm k,0)=\id$ to $U(\bm k,1)=U(\bm k)$, which is not a loop. To close it, we choose a reference quasienergy $\varepsilon_j$ in a gap and define the Floquet Hamiltonian
\begin{equation}
 H_j=\ii\log_jU\new{=\sum_n\ell^{(j)}_nP_n,\qquad \ell^{(j)}_n\equiv\varepsilon_n\pmod{2\pi},\quad \varepsilon_j-2\pi<\ell^{(j)}_n<\varepsilon_j},
 \label{eq:sm:Hj}
\end{equation}
\new{where $P_n$ projects onto band $n$ of $U$, of quasienergy $\varepsilon_n$, and $\ell^{(j)}_n$ is this quasienergy lifted to the interval that ends at the cut, as in Eq.~\eqref{eq:logliftsproof}} (Fig.~\ref{fig:sm:quasicircle}). It is the static Hamiltonian that reaches the same $U$ after unit time. Running this static evolution backward gives the periodized evolution
\begin{equation}
 \new{U_j(\bm k,t)}=U(\bm k,t)\,e^{\ii tH_j(\bm k)},
 \label{eq:sm:Vj}
\end{equation}
which equals $\id$ at $t=0$ and $t=1$. It is thus a map from the three-torus of $(t,k_x,k_y)$ to the unitary group, and its degree, with orientation $(t,k_x,k_y)$ and $A_\xi=\new{U_j^{-1}\partial_\xi U_j}$, is the Floquet winding of the gap containing $\varepsilon_j$~\cite{Rudner2013,Graf2018},
\begin{equation}
 W_j^{\rm bulk}=\frac{1}{8\pi^2}\int_0^1dt\int_{T^2}d^2k\,
 \tr\{A_t[A_{k_x},A_{k_y}]\}.
 \label{eq:bulkRudner}
\end{equation}
It is the winding $W_g$ of the Letter for the gap $g$ that contains $\varepsilon_j$, and it equals the net number of chiral edge modes in this gap: the static evolution $e^{-\ii tH_j}$ has no edge states at $\varepsilon_j$, which lies beyond its outermost bands, so the net flow of edge states through $\varepsilon_j$ is that of the loop \new{$U_j$}, with the sign of Eq.~\eqref{eq:sm:bulkedge}~\cite{Rudner2013,Graf2018}.

\new{All signs in this Supplemental Material rest on three conventions: the windings are oriented by $(t,k_x,k_y)$ as in Eq.~\eqref{eq:bulkRudner}, and on the kagome lattice by $(t,k_1,k_2)$, with $(k_1,k_2)$ identified with $(k_x,k_y)$ as in Sec.~\ref{sec:kagomecones}; edge indices refer to the left edge of the half-space $x\geq0$, or $n\geq0$ on the kagome lattice, where $W_j^{\partial,\rm L}=-W_j^{\rm bulk}$ by Eq.~\eqref{eq:sm:bulkedge}; and the anomalous invariant of the response literature is $W_{\rm A}=-W_j^{\rm bulk}$, since its winding integral orders the spatial derivatives as $(k_y,k_x)$~\cite{PeraltaGavensky2025,PeraltaGavensky2026}. With these conventions, from $\mu>0$ to $\mu<0$ the two-pulse descendants change from $W_j^{\rm bulk}=0$ to $-1$ in every gap, Eq.~\eqref{eq:allgapsdrive}, and the kagome descendants from $0$ to $+1$, Eq.~\eqref{eq:kagomeW}, because the two drives have opposite chirality, whereas the parity of the jump, Eq.~\eqref{eq:response_parity_general}, is independent of all conventions.}

\new{For two cuts $\varepsilon_a<\varepsilon_b<\varepsilon_a+2\pi$, the bands between them, with $\ell^{(a)}_n<\varepsilon_b-2\pi$, are lifted by $2\pi$ more in $H_b$ than in $H_a$, so that
\begin{equation}
 H_b-H_a=2\pi P_{ab},\qquad P_{ab}=\sum_{\ell^{(a)}_n<\varepsilon_b-2\pi}P_n,
 \label{eq:sm:HbHa}
\end{equation}
and since $H_a$ and $H_b$ commute, the loops of Eq.~\eqref{eq:sm:Vj} obey $U_b(\bm k,t)=U_a(\bm k,t)\,e^{2\pi\ii tP_{ab}}$.} With the Chern number of a band,
\begin{equation}
 C(P)=\frac{1}{2\pi\ii}\int_{T^2}\tr\{P[\partial_{k_x}P,\partial_{k_y}P]\}\,d^2k
 \label{eq:Cprojector}
\end{equation}
\cite{AvronSeilerSimon1983}, and the winding of a projector loop, Eq.~\eqref{eq:projectorwinding}, this gives the relation of Ref.~\cite{Rudner2013},
\begin{equation}
 W^{\rm bulk}(\varepsilon_b)-W^{\rm bulk}(\varepsilon_a)=C(P_{ab})\new{=\sum_{\ell^{(a)}_n<\varepsilon_b-2\pi}C(P_n)},
 \label{eq:sm:windingChern}
\end{equation}
\new{where the second equality, for bands separated by gaps, is the Whitney sum formula $c_1(E\oplus F)=c_1(E)+c_1(F)$ for the complex band bundles over $T^2$~\cite{Nakahara2003}. Hence} a descendant with vanishing band Chern numbers \new{has} one common winding, and Eq.~\eqref{eq:main_response_jump} compares the common windings of two such descendants.

\subsection{Gapped descendants with vanishing Chern numbers}\label{sec:mass}
\new{For a uniform mass to turn the metal into a trivial or an anomalous insulator, as stated in the Letter, the descendants on both sides must have vanishing band Chern numbers. We show this, together with the fact used in Sec.~\ref{sec:massjunctions} that a reference gap closes only where the mass of its own cone vanishes.} A uniform nonzero mass keeps every reference gap open, and each band then deforms to a momentum-independent projector, so its Chern number vanishes~\cite{AvronSeilerSimon1983}. We show this with $u_m$ in place of $u_0$ in the constructions of Sec.~\ref{sec:constructions}. For odd $N$ the characteristic polynomial is $\chi_N(\lambda)=\lambda^N-q\lambda^{N-1}-p\lambda+1$, as in Eq.~\eqref{eq:charodd}. The reference gaps lie at the $N$th roots of unity $\zeta_j=e^{2\pi\ii j/N}$, that is, at the quasienergies $\varepsilon_j=-2\pi j/N$ of the parent cones, and
\begin{equation}
 \chi_N(\zeta_j)=2-q\zeta_j^{-1}-p\zeta_j=2[1-\operatorname{Re}(p\zeta_j)]\geq0,
 \label{eq:fixedgaps}
\end{equation}
since $q=p^*$ and $|p|\leq1$. It vanishes only if $|p|=1$, which requires $d_2=m=0$, and $p\zeta_j=1$, which on $k_x=0$ is the position of cone $j$; $k_x=\pi$ is excluded by Eq.~\eqref{eq:alphabound}. The gap at $\varepsilon_j$ is therefore open if and only if the mass at cone $j$ is nonzero, for any profile $m(k_y)$. For a uniform mass $\mu\neq0$ all $N$ gaps stay open as $\mu\to\pm\infty$, where $p,q\to0$ and $U_N$ becomes momentum independent with characteristic polynomial $\lambda^N+1$, one eigenvalue between each pair of neighboring $\zeta_j$. Each band thus deforms to a constant onsite projector, and
\begin{equation}
 C_a=0\quad\text{for every band and either sign of }\mu .
 \label{eq:Czero}
\end{equation}
For even $N$ the two-band unitary $u_\mu$ with $\mu\neq0$ has no eigenvalue $\pm1$, since that requires $d_1=d_2=\mu=0$, and $u_\mu\to\pm B_2$ with $B_2=-\ii\sigma_y$ as $\mu\to\pm\infty$; the roots keep all $2M$ gaps $\pi j/M$ open and inherit $C_a=0$. The conclusion extends to any profile whose cone masses have one sign, along the straight path to the uniform mass. In terms of the cone charges $Q$ of Sec.~\ref{sec:responsejump}, a uniform mass reversal gives every cone the same charge, so each band, which touches one cone above and one below, receives $Q-Q=0$, while every winding shifts by $Q$, a transfer that is possible only on the quasienergy circle [Fig.~\ref{fig:sm:counting}(c,d)].

\subsection{Phase diagrams}\label{sec:massjunctions}
\begin{figure}[htbp]
\centering
\import{figures/}{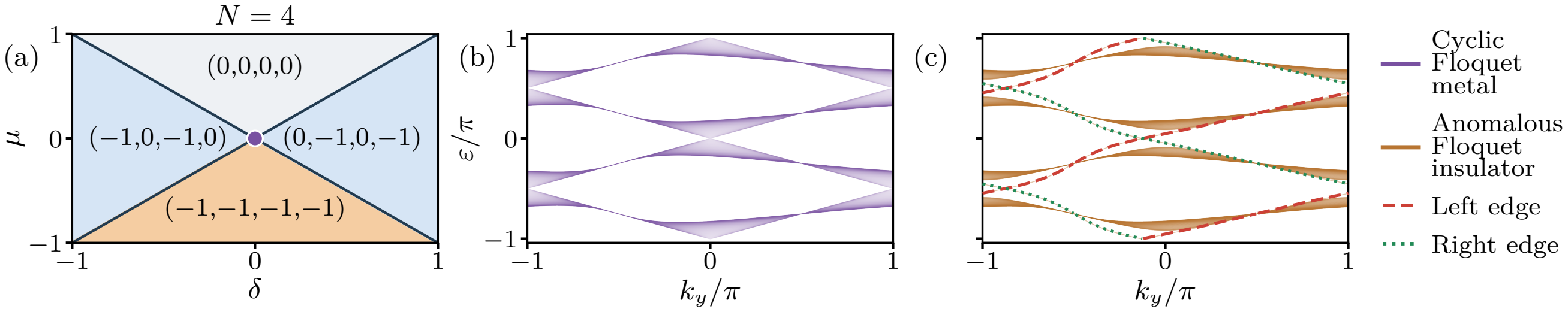}
\caption{\textbf{Four-band cyclic Floquet metal and its descendants.} (a) Phase diagram of the root family versus uniform mass $\mu$ and relative mass $\delta$, with $m(k_y)=\mu+\delta\cos k_y$. Winding tuples refer to the cuts $(0,\pi/2,\pi,3\pi/2)$; gray, orange, and blue denote trivial, anomalous, and Chern chambers. The masses of the root family are paired, which gives four chambers. (b) Spectrum of the cyclic Floquet metal at $\mu=\delta=0$, projected along $k_x$. (c) Strip spectrum of the anomalous Floquet insulator at uniform $\mu=-0.6$: bulk (orange) and left (dashed red) and right (dotted green) edge states. All panels use $\alpha=1$.}
\label{fig:n4overview}
\end{figure}

The \new{phase diagrams of Fig.~\ref{fig:concept} follow from one fact, shown in Sec.~\ref{sec:mass}: a reference gap closes only where the mass of its own cone vanishes. The zero lines of the cone masses are therefore the only phase boundaries, and each chamber is labeled by the signs of the cone masses, which fix its windings. The} diagrams of Figs.~\ref{fig:concept} and~\ref{fig:n4overview} use the profiles
\begin{equation}
 m(k_y)=\mu+\delta\cos k_y\quad(N=2,4),\qquad m(k_y)=\mu+\delta\sin k_y\quad(N=3),
 \label{eq:junctiontextures}
\end{equation}
with $\alpha=1$ for $N=2,4$ and $\alpha=3$ for $N=3$. The cones of $N=2$ have the masses $m_0=\mu+\delta$ and $m_\pi=\mu-\delta$, and those of $N=3$, at $\varepsilon_j=0,-2\pi/3,2\pi/3$, the masses
\begin{equation}
 (m_0,m_1,m_2)=(\mu,\ \mu+\sqrt3\delta/2,\ \mu-\sqrt3\delta/2).
 \label{eq:junctionmasses}
\end{equation}
\new{As} for the two Dirac masses of the Haldane model~\cite{Haldane1988}, the zero lines of the cone masses give four chambers for $N=2$ and six for $N=3$, which meet at the parent. The chamber with all masses positive deforms to the uniform positive mass, where all windings vanish (Sec.~\ref{sec:drivewinding}), and crossing one mass-zero line changes the winding of one gap by the charge of its cone, which is that of the uniform transition, Eq.~\eqref{eq:allgapsdrive}. With $f(m)=0$ for $m>0$ and $f(m)=-1$ for $m<0$, the windings are therefore
\begin{equation}
 \bm W_2=(f(m_0),f(m_\pi)),\qquad \bm W_3=(f(m_0),f(m_1),f(m_2)),
\end{equation}
each entry depending only on the mass of the cone at that cut. Paths that avoid the parent cross the zero lines one at a time and pass through Chern phases, with the band Chern numbers of Eq.~\eqref{eq:sm:windingChern}; a path through the parent reverses all cone masses at once. For $N=4$ the root keeps the cone masses of $u_m$, and each cone lifts to two gaps, so $\bm W_4=(f(m_0),f(m_\pi),f(m_0),f(m_\pi))$ at the cuts $(0,\pi/2,\pi,3\pi/2)$, with four chambers and paired transitions (Fig.~\ref{fig:n4overview}); an additional onsite pulse makes the four cone masses independent. We checked all fourteen chambers by integrating Eq.~\eqref{eq:bulkRudner} at every cut and computing the band Chern numbers on a $61\times61$ grid~\cite{FHS2005} (Table~\ref{tab:chambers}).

\begin{table}[htbp]
\caption{\textbf{Chamber and kagome checks.} One representative $(\mu,\delta)$ per chamber of Fig.~\ref{fig:concept}(a,d) and Fig.~\ref{fig:n4overview}(a), with the predicted windings $\bm W$ at the cuts $(0,\pi)$, $(0,-2\pi/3,2\pi/3)$, and $(0,\pi/2,\pi,3\pi/2)$, the band Chern numbers $\bm C$ of the bands in order of increasing quasienergy, starting above the cut at zero, and the largest deviation of the integrated windings from $\bm W$ on the joint grids $(N_k,N_t)=(24,48)$ and $(40,80)$. The computed Chern numbers deviate from the listed integers by less than $10^{-14}$ in the rows with $N=2,3,4$. The last two rows are the nine-pulse kagome drive of Sec.~\ref{sec:kagome} at the cuts $(0,-2\pi/3,2\pi/3)$, with $\mu=\mp\mu_*/2$ and the grids $(N_k,N_t)=(24,54)$ and $(40,90)$; their Chern numbers are the differences of the integrated windings.}
\label{tab:chambers}
\begin{ruledtabular}
\begin{tabular}{ccccccc}
$N$ & $\mu$ & $\delta$ & $\bm W$ & $\bm C$ & dev.\ $(24,48)$ & dev.\ $(40,80)$\\
\hline
 2 & $0.68$ & $0$ & $(0,0)$ & $(0,0)$ & $5.1\times10^{-4}$ & $7.8\times10^{-5}$\\
 2 & $0$ & $-0.68$ & $(-1,0)$ & $(1,-1)$ & $4.0\times10^{-3}$ & $5.2\times10^{-4}$\\
 2 & $-0.68$ & $0$ & $(-1,-1)$ & $(0,0)$ & $4.0\times10^{-3}$ & $5.1\times10^{-4}$\\
 2 & $0$ & $0.68$ & $(0,-1)$ & $(-1,1)$ & $4.4\times10^{-3}$ & $5.8\times10^{-4}$\\
 3 & $0.254$ & $0.68$ & $(0,0,-1)$ & $(-1,1,0)$ & $4.7\times10^{-2}$ & $1.1\times10^{-2}$\\
 3 & $0.68$ & $0$ & $(0,0,0)$ & $(0,0,0)$ & $6.4\times10^{-4}$ & $1.0\times10^{-4}$\\
 3 & $0.254$ & $-0.68$ & $(0,-1,0)$ & $(0,-1,1)$ & $3.2\times10^{-2}$ & $8.8\times10^{-3}$\\
 3 & $-0.254$ & $-0.68$ & $(-1,-1,0)$ & $(1,-1,0)$ & $8.4\times10^{-2}$ & $1.9\times10^{-2}$\\
 3 & $-0.68$ & $0$ & $(-1,-1,-1)$ & $(0,0,0)$ & $1.4\times10^{-2}$ & $2.2\times10^{-3}$\\
 3 & $-0.254$ & $0.68$ & $(-1,0,-1)$ & $(0,1,-1)$ & $6.2\times10^{-2}$ & $1.5\times10^{-2}$\\
 4 & $0.68$ & $0$ & $(0,0,0,0)$ & $(0,0,0,0)$ & $5.8\times10^{-4}$ & $8.8\times10^{-5}$\\
 4 & $0$ & $-0.68$ & $(-1,0,-1,0)$ & $(1,-1,1,-1)$ & $3.3\times10^{-3}$ & $4.3\times10^{-4}$\\
 4 & $-0.68$ & $0$ & $(-1,-1,-1,-1)$ & $(0,0,0,0)$ & $3.0\times10^{-3}$ & $3.8\times10^{-4}$\\
 4 & $0$ & $0.68$ & $(0,-1,0,-1)$ & $(-1,1,-1,1)$ & $2.9\times10^{-3}$ & $3.7\times10^{-4}$\\
\hline
 kag. & $-0.302$ & -- & $(1,1,1)$ & $(0,0,0)$ & $4.7\times10^{-3}$ & $1.8\times10^{-3}$\\
 kag. & $0.302$ & -- & $(0,0,0)$ & $(0,0,0)$ & $3.2\times10^{-3}$ & $1.1\times10^{-3}$\\
\end{tabular}
\end{ruledtabular}
\end{table}

\subsection{The antipodal parity rule}\label{sec:responsejump}
\begin{figure}[t]
\centering
\begin{tikzpicture}[font=\small,x={(1cm,0cm)},y={(0.45cm,0.32cm)},z={(0cm,1cm)}]
  \draw[-stealth,black!55] (-1.8,0,0)--(1.9,0,0) node[right,font=\scriptsize]{$k_x$};
  \draw[-stealth,black!55] (0,-2.2,0)--(0,2.4,0) node[above right,font=\scriptsize]{$k_y$};
  \draw[-stealth,black!55] (0,0,-1.6)--(0,0,1.7) node[above,font=\scriptsize]{$s$};
  \shade[ball color=blue!10,opacity=0.55] (0,0,0) circle (1.05cm);
  \draw[blue!60!black,thin] (0,0,0) circle (1.05cm);
  \draw[blue!60!black,thin,dashed] (1.05,0,0) arc (0:180:1.05cm and 0.32cm);
  \draw[blue!60!black,thin] (-1.05,0,0) arc (180:360:1.05cm and 0.32cm);
  \fill[red!75!black] (0,0,0) circle (2.2pt);
  \node[font=\scriptsize,text=red!75!black,anchor=west] at (0.12,0,0.12) {$p$};
  \draw[-stealth,thick,orange!80!black] (-1.55,0,-0.9)--(-1.55,0,0.9);
  \node[font=\scriptsize,text=orange!80!black,anchor=east] at (-1.65,0,0) {$s<0\to s>0$};
  \node[font=\scriptsize,text=blue!60!black] at (-0.95,0,1.0) {$S^2_p$};
\end{tikzpicture}
\caption{\textbf{A cone as a Weyl point.} In the space of momentum and the family parameter $s$, a simple cone at $s=0$ is an isolated degeneracy. The small sphere $S^2_p$ around it, times the time circle, is the linking manifold on which the local charge $Q_p=\pm1$ is evaluated; crossing $s=0$ reverses the mass of the cone.}
\label{fig:sm:weyl}
\end{figure}
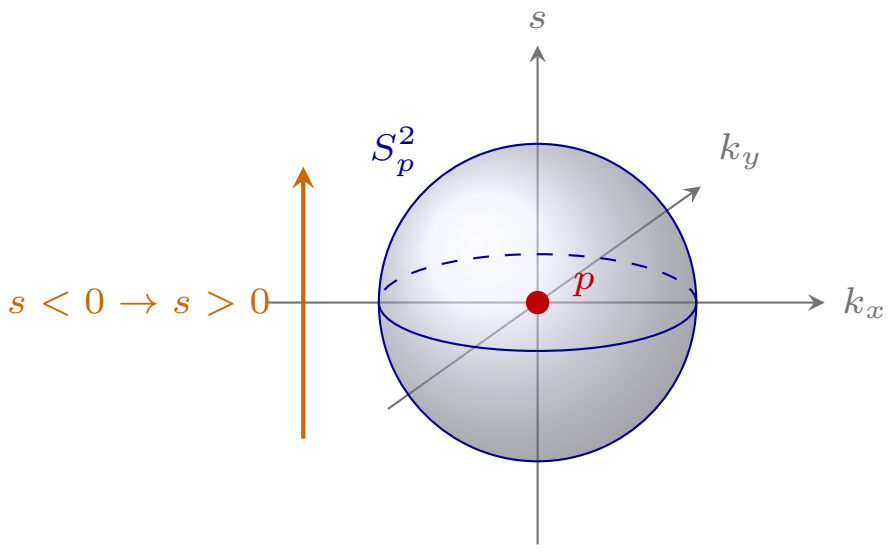

Equation~\eqref{eq:main_response_jump} of the Letter holds for any drive taken through the parent from one gapped descendant to another under the following hypotheses. Let $U(t,\bm k;s)$ be a smooth, exponentially local family of Hamiltonian drives with $U(0,\bm k;s)=\id$, in which $s$ crosses the parent at $s=0$; at $s=0$ the stroboscopic operator \new{obeys Eq.~\eqref{eq:SMreal} with an onsite $\Theta$}, a constant determinant, and only simple cones, while the drive need not be symmetric at intermediate times. With $\Delta X=X(s_0)-X(-s_0)$, we require for each compared gap:
\begin{enumerate}
\item A reference cut $\varepsilon_j$ stays outside the spectrum for $0<|s|\leq s_0$ and, at $s=0$, meets it exactly at the cones $\mathcal N_{g(j)}$ of one pair, which we call $g(j)$.
\item At each of these cones the family crosses the mass transversely,
\begin{equation}
 h_p(\bm q,s)=h_{0,p}\id+\bm d_p(\bm q,s)\cdot\bm\sigma,\qquad
 \det\frac{\partial(d_{p,x},d_{p,y},d_{p,z})}{\partial(q_x,q_y,s)}\bigg|_{0}\neq0,
 \label{eq:response_transverse}
\end{equation}
in a smooth two-state basis, so that each cone is an isolated Weyl point in the space of $(\bm q,s)$~\cite{Nathan2015,Unal2019}.
\item The other bands stay separated from the cut, and no other gap closing at the cut occurs.
\end{enumerate}
The change of the winding is then the sum of the local charges of the closing points~\cite{Nathan2015,Gomi2020,Unal2019}, and we derive it to set the conventions. Away from the cones, \new{$U_j(\bm k,t)$} of Eq.~\eqref{eq:sm:Vj} is a smooth loop, and the integrand of Eq.~\eqref{eq:bulkRudner} is a closed form~\cite{Graf2018}. Removing small balls around the cones in $(k_x,k_y,s)$, Stokes' theorem gives
\begin{equation}
 \Delta W_j^{\rm bulk}=\sum_{p\in \mathcal N_{g(j)}}Q_p,
 \label{eq:response_local_sum}
\end{equation}
where $Q_p$ is the winding on the time circle times a small sphere $S^2_p$ around the cone (Fig.~\ref{fig:sm:weyl}). On $S^2_p$, $H_j$ differs from a local Floquet Hamiltonian $H_{\rm loc}$, whose cut avoids the local spectrum, by $2\pi$ times the projector $P_p$ onto one touching state, as in Sec.~\ref{sec:allwalltheorem}. Hence \new{$U_j$} factors into the loop $U(t)e^{\ii tH_{\rm loc}}$, which extends over the ball and has no winding, and the projector loop $e^{\pm2\pi\ii tP_p}$, whose winding is $\pm C(P_p)$ by Eq.~\eqref{eq:projectorwinding}. Equation~\eqref{eq:response_transverse} makes $\bm d_p/|\bm d_p|$ a map of degree $\pm1$ on $S^2_p$~\cite{Hatcher2002}, so $|C(P_p)|=1$ and $Q_p=\pm1$. By Eq.~\eqref{eq:swallwalls}, $\#\mathcal N_{g(j)}$ has the parity $\nu_{\rm SW}$, and modulo two
\begin{equation}
 \Delta W_j^{\rm bulk}\bmod2=\#\mathcal N_{g(j)}\bmod2=\nu_{\rm SW}(U(s=0)).
 \label{eq:response_parity_general}
\end{equation}
An odd parent parity thus forces a nonzero jump in every compared gap; only its parity is determined, since the charges need not have equal signs. The straight path $(\mu,\delta)\mapsto(-\mu,-\delta)$ between antipodal chambers reverses every cone mass linearly and satisfies the hypotheses, which gives the antipodal rule of the Letter.

The parity rule has three limits. First, odd jumps do not imply vanishing Chern numbers: for $N=2$ with $\mu=0$ and $\delta=s$, $(W_0,W_\pi)$ changes from $(-1,0)$ to $(0,-1)$, so both jumps are odd while the band Chern number is $\pm1$; that one descendant is anomalous needs vanishing Chern numbers on both sides. Second, the comparison needs one continuous family; appending the same Floquet loop to both sides leaves the difference unchanged, but unrelated drives are not covered. Third, parity does not require a trivial side: appending a winding-one loop~\cite{Rudner2013,RoyHarper2017} to the kagome family shifts its common windings from $0$ and $1$ to $1$ and $2$ without changing the stroboscopic operator, so the trivial--anomalous pairs of our models are model-specific results.

\section{Drives}\label{sec:drives}
\new{This section answers two questions that the bulk analysis leaves open: how a drive can produce a parent with $\nu_{\rm SW}=1$ (Secs.~\ref{sec:leaveclass}, \ref{sec:quench}, and \ref{sec:kagome}), and which absolute windings its descendants have, which the bulk operator does not fix and the half-space operator does (Secs.~\ref{sec:fredholm} and \ref{sec:kagome}).} We generate the parents as stroboscopic operators of piecewise-constant pulses with period $T=1$, as in the Rudner--Lindner--Berg--Levin model~\cite{Rudner2013}.

\subsection{Symmetry of the drive within the period}\label{sec:leaveclass}
A drive that evolves the identity into a symmetric $U$ with $\nu_{\rm SW}=1$ must break the symmetry during the period. If every partial-period propagator $U(t,\bm k)$ were symmetric, the drive would be a homotopy through symmetric unitaries, with cones allowed, from $\id$ to the parent, and homotopy invariance~\cite{Nakahara2003} would give $\nu_{\rm SW}(U)=\nu_{\rm SW}(\id)=0$. The departure is controlled when the stroboscopic operator has the form
\begin{equation}
 U=AMA^T,\qquad M^T=M,
\end{equation}
with the chronological segments $A^T$, $M$, and $A$, where $A$ is unitary and possibly momentum dependent, and $M$ is symmetric. Then $U$ is symmetric and, by Eq.~\eqref{eq:congruencebundle}, $\nu_{\rm SW}(U)=\nu_{\rm SW}(M)$ for arbitrary outer factors\new{, so that the obstruction must be generated in the middle segment}. The conventional time-symmetric protocol $H(t)^T=H(T-t)$, used to impose a symmetry on the stroboscopic operator, is the case $M=\id$ with $A=F^T$, $F$ the evolution over half a period, so $U=F^TF$ has $\nu_{\rm SW}=0$. The kagome parent of Eq.~\eqref{eq:kagomeparent} is the case $A=G$ and $M=D$.

\subsection{Two-pulse factorization}\label{sec:quench}
\new{To realize the parents of Sec.~\ref{sec:constructions} by a drive for every band number, and to obtain from the drive a half-space operator, we} write the parents as the product of two pulses, an onsite unitary $B_N$ followed by a rotation about a flat-band Chern Hamiltonian $Q_N$; the mass enters only through the rotation angle. For two bands,
\begin{equation}
 Q_C=\frac{d_1\sigma_x-d_0\sigma_y-d_2\sigma_z}{\bar d_0},\qquad Q_C^2=\id,\qquad B_2=-\ii\sigma_y ,
 \label{eq:SMQchern}
\end{equation}
with the functions of Eq.~\eqref{eq:seed}, so $(\id\pm Q_C)/2$ are the band projectors of a Chern insulator~\cite{Rudner2013,RoyHarper2017}. Pauli multiplication gives
\begin{equation}
 e^{-\ii\phi_mQ_C}B_2=u_m,\qquad \cos\phi_m=\frac{m}{\bar d},\qquad \sin\phi_m=\frac{\bar d_0}{\bar d},
 \label{eq:SMmassfactor}
\end{equation}
so the parent is the rotation by $\phi_0=\pi/2$. With an onsite generator $e^{-\ii H_{\rm on}}=B_N$, the drive $H=H_{\rm on}/\tau$ for $0\leq t<\tau$ and $H=\phi_mQ_N/(1-\tau)$ for $\tau\leq t<1$ has the stroboscopic operator
\begin{equation}
 U_{F,N}=e^{-\ii\phi_mQ_N}B_N ;
 \label{eq:sm:UFN}
\end{equation}
we use $\tau=1/2$. The edge index of Sec.~\ref{sec:fredholm} requires exponentially local kernels, $\|U_{\bm r,\bm r'}\|\leq Ce^{-\kappa|\bm r-\bm r'|}$~\cite{Graf2018,Tauber2018}. The numerator of $Q_C$ has only onsite and nearest-neighbor terms, and by Eq.~\eqref{eq:rhomin} its normalization and $\phi_m$ are analytic near the real torus, so the second pulse is exponentially local, though not of finite range~\cite{Benzi2013}.

For odd $N$ we embed $Q_C$ on orbitals $1$ and $N$, $Q_N=Q_C|_{(1,N)}$ with $Q_N^2=P_A=\ket1\bra1+\ket N\bra N$, and take the signed cyclic shift
\begin{equation}
 B_N=\sum_{a=1}^{N-1}\ket{a+1}\bra a-\ket1\bra N,\qquad B_N^N=-\id .
 \label{eq:generalQB}
\end{equation}
For $N=3$, $B_3=B_2^{(13)}P_{12}$ and $e^{-\ii\phi_mQ_3}B_3$ is $U_{N=3}$ of Eq.~\eqref{eq:Uswap}. For general odd $N$, $U_{F,N}$ is \new{the unitary of Sec.~\ref{sec:odd}, Eq.~\eqref{eq:Ufive} for $N=5$, and} a constant Fourier transform of the first $L=N-1$ orbitals diagonalizes its cyclic shift to $\Gamma^2$ and maps it to the rank-one model of Eq.~\eqref{eq:oddfactor} with mass $m$.\footnote{With $(F_L)_{\ell a}=L^{-1/2}e^{\ii\pi\ell/L}e^{2\pi\ii\ell(a-1)/L}$ one has $F_Le_1=w$, $F_Le_L=w^*$, and $F_LC_L(1)F_L^\dagger=\Gamma^2$ for the shift $C_L(1)$; with $\mathcal W_N=\diag(F_L,1)$, $\mathcal W_NU_{F,N}\mathcal W_N^\dagger$ has the blocks $\Gamma^2+(p-1)ww^T$, $r_+w$, $r_-w^T$, and $q$. For $N=3$, $\mathcal W_3=\mathcal W$. At $m=0$ the protecting antiunitary is $K$ in this symmetric basis and $(\mathcal W_N^\dagger\mathcal W_N^*)K$ in the original basis of $U_{F,N}$, so that $V_0=\mathcal W_N^\dagger$.} For even $N=2M$ we place the Chern pulse on sector $0$ of the cyclic root,
\begin{equation}
 Q_{2M}=\ket0\bra0\otimes Q_C,\qquad P_A=\ket0\bra0\otimes\id_2,\qquad
 B_{2M}=\Sigma\,\diag(\id_2,\ldots,\id_2,B_2),
 \label{eq:evenQB}
\end{equation}
with $\Sigma$ the cyclic shift of the sectors, and Eq.~\eqref{eq:SMmassfactor} gives $e^{-\ii\phi_mQ_{2M}}B_{2M}=\mathcal C_M[u_m]$ at every mass.

\subsection{Edge index and half-space operator}\label{sec:fredholm}\label{sec:drivewinding}
\new{Since the bulk operator fixes only the differences between the windings, we define here the edge index of the half-space operator, which fixes the remaining integer, and compute it for the two-pulse models, Eq.~\eqref{eq:allgapsdrive}.} The windings of Sec.~\ref{sec:windings} also follow from the stroboscopic operator $\widehat U$ on the half-space $x\geq0$, which has an edge at $x=0$ and is translation invariant along $y$~\cite{Graf2018,Tauber2018}. With the projector $\Lambda_x$ onto $x\geq0$ and the truncation $\mathsf T_x(A)=\Lambda_xA\Lambda_x$ of an operator to the half-space, we compare $\widehat U$ with the static reference built from the Floquet Hamiltonian $H_j$ of Eq.~\eqref{eq:sm:Hj},
\begin{equation}
 U_{{\rm ref},j}=e^{-\ii\mathsf T_x(H_j)},\qquad \mathcal V_j=\widehat UU_{{\rm ref},j}^\dagger .
\end{equation}
Both have the same bulk, so the relative unitary $\mathcal V_j$ differs from $\id$ only near the edge. With $\Lambda_y$ the projector onto $y\geq0$, the edge index is
\begin{equation}
 W_j^\partial=\Tr\bigl(\mathcal V_j^{\dagger}[\Lambda_y,\mathcal V_j]\bigr)
 =\Tr\bigl[\widehat U^\dagger\Lambda_y\widehat U
 -e^{\ii\mathsf T_x(H_j)}\Lambda_ye^{-\ii\mathsf T_x(H_j)}\bigr]\in\mathbb Z ,
 \label{eq:Fredholm}
\end{equation}
which is finite for exponentially local kernels. Physically, $\mathcal V_j^\dagger\Lambda_y\mathcal V_j-\Lambda_y$ is the change of the projector onto $y\geq0$ during one period, and its trace is the net number of particles that $\mathcal V_j$ moves across the line $y=0$. It is an integer because it is the index of a pair of projections~\cite{ASS1994,Graf2018}, and it equals the net number of edge states of $\widehat U(k_y)$ whose quasienergy crosses $\varepsilon_j$ as $k_y$ runs over its period. A single boundary channel $(\mathcal V\psi)(y)=\psi(y+1)$, which moves every particle one site toward smaller $y$, has
\begin{equation}
 \mathcal V^\dagger\Lambda_y\mathcal V-\Lambda_y=-\ket0\bra0 ,
 \label{eq:sm:channel}
\end{equation}
and index $-1$. For the left edge and the orientation of Eq.~\eqref{eq:bulkRudner}, a local Hamiltonian drive obeys~\cite{Graf2018,Tauber2018}
\begin{equation}
 W_j^{\partial,\mathrm L}=-W_j^{\rm bulk} .
 \label{eq:sm:bulkedge}
\end{equation}
The relative unitaries of two cuts differ only by the static references, so by Eq.~\eqref{eq:sm:windingChern} the edge indices of two gaps differ by a band Chern number, for any half-space operator with the given bulk. The common value of a phase with vanishing Chern numbers is set by $\widehat U$ and not by the bulk operator alone. Two half-space operators with the same bulk differ by a unitary at the boundary, which shifts all gap windings by its chiral index~\cite{Graf2018,GNVW2012}, whereas local changes of the edge termination leave the index unchanged.\footnote{Local boundary potentials or bonds leave the edge index unchanged~\cite{Graf2018}, since boundary-confined Hamiltonian modifications generate no anomalous one-dimensional chiral flow~\cite{GNVW2012}. In a continuous family the relative chiral index is constant, so a common shift does not alter the winding changes across the parent.}

\begin{figure}[t]
\centering
\begin{tikzpicture}[font=\small]
  \fill[blue!6] (-0.5,-0.55) rectangle (4.5,1.6);
  \draw[thick,black!70] (-0.5,-0.55)--(-0.5,1.6);
  \node[font=\scriptsize,text=black!70,anchor=north] at (-0.5,-0.55) {edge};
  \foreach \x in {-3,...,4}{
    \fill[black!75] (\x,0) circle (2.2pt);
    \node[font=\scriptsize,below=3pt] at (\x,0) {$\x$};}
  \foreach \t/\w/\h in {1/1.2/35,2/0.75/45,3/0.45/55}{
    \draw[blue!60!black,line width=\w pt] (0,0.08) to[out=\h,in=180-\h] (\t,0.08);
    \draw[black!45,dashed,line width=\w pt] (0,0.08) to[out=180-\h,in=\h] (-\t,0.08);}
  \foreach \t/\w/\h in {2/0.75/60,3/0.45/68}{
    \draw[black!45,dashed,line width=\w pt] (1,0.08) to[out=180-\h,in=\h] (1-\t,0.08);}
  \node[font=\scriptsize,text=blue!60!black] at (3.6,1.35) {kept};
  \node[font=\scriptsize,text=black!55] at (-2.3,1.35) {removed by $\mathsf T_x$};
\end{tikzpicture}
\caption{\textbf{Truncation of a generator.} Columns of unit cells at fixed $k_y$ and some hoppings of the generator $\phi_mQ_N$ from the columns $x=0$ and $x=1$; their exponential decay with range is indicated by the line width. The truncation $\mathsf T_x$ keeps the hoppings with $x,x'\geq0$ (solid) and removes those that cross the edge (dashed), which keeps the generator Hermitian and $\widehat U_N$ unitary.}
\label{fig:sm:truncation}
\end{figure}
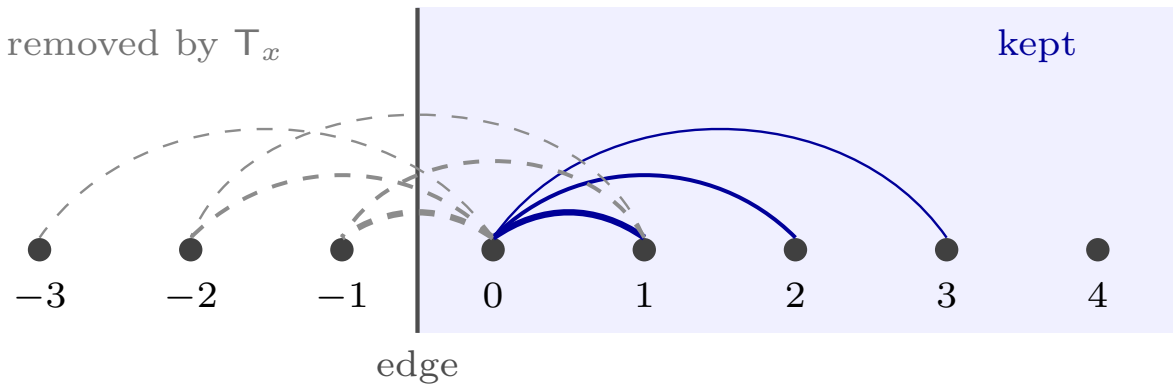

Following Graf and Tauber~\cite{Graf2018,Tauber2018}, we obtain the half-space operator by truncating the generators of the pulses. The onsite factor $B_N$ has no hopping, and at fixed $k_y$ the generator $\phi_mQ_N$ hops between the columns $x$ and $x'$ of unit cells with the Fourier amplitude $\int\frac{dk_x}{2\pi}e^{\ii k_x(x-x')}\phi_mQ_N(\bm k)$. Keeping the amplitudes with $x,x'\geq0$ (Fig.~\ref{fig:sm:truncation}) gives
\begin{equation}
 \widehat U_N=e^{-\ii\mathsf T_x(\phi_mQ_N)}B_N ,
\end{equation}
which is unitary for every mass, including the parent, since the truncated generator is Hermitian. Truncating the pulses of the drive at the edge gives $\widehat U_N$, so the index of $\widehat U_N$ fixes the winding of the drive, with the sign of Eq.~\eqref{eq:sm:bulkedge}.

The absolute windings follow from the two limits of a uniform mass $\mu$. For a smooth projector $P$, the projector loop \new{$U_P(t)$}$=e^{-2\pi\ii tP}=\id+(e^{-2\pi\ii t}-1)P$ has $\tr\{A_t[A_{k_x},A_{k_y}]\}=8\pi\ii\sin^2(\pi t)\tr\{P[\partial_{k_x}P,\partial_{k_y}P]\}$, so Eqs.~\eqref{eq:bulkRudner} and \eqref{eq:Cprojector} give~\cite{Rudner2013,RoyHarper2017}
\begin{equation}
 W[\new{U_P}]=-C(P).
 \label{eq:projectorwinding}
\end{equation}
The unit vector $(d_1,-d_0,-d_2)/\bar d_0$ of $Q_C$ differs from $\bm n$ of Eq.~\eqref{eq:degree} by an orientation-reversing orthogonal map, so the positive band of the pulse generator $Q_N$, which is not a Floquet band, has for every $N$
\begin{equation}
 P_+=\frac{P_A+Q_N}{2},\qquad C(P_+)=+1.
 \label{eq:Chernplus}
\end{equation}
As $\mu\to+\infty$, every reference gap stays open and $\phi_\mu\to0$, so $\widehat U=B_N$ is onsite and the winding vanishes. As $\mu\to-\infty$, $\phi_\mu\to\pi$, and during the second pulse $e^{-\ii\pi tQ_N}=e^{-2\pi\ii tP_+}e^{\ii\pi tP_A}$, with $t\in[0,1]$ the rescaled time of the pulse. The first factor is a projector loop of winding $-C(P_+)=-1$, and the remaining factors are momentum independent. Since the deformations keep every reference gap open,
\begin{equation}
 W_j^{\rm bulk}=\begin{cases}-1,&\mu<0,\\0,&\mu>0,\end{cases}\qquad C_a=0,\qquad N\geq2 .
 \label{eq:allgapsdrive}
\end{equation}
For even $N$ the active projector is a constant embedding of the two-band projector, so the result holds in every gap without a factor $M$. The edge gives the same integers: at $\mu\to-\infty$ the truncated generator $\mathsf T_x(Q_N)$ has one chiral edge mode, since $C(P_+)=1$, whose quasienergy winds once and crosses every gap, as discussed in the Letter, and Eq.~\eqref{eq:sm:bulkedge} gives the left-edge index $+1$ in every gap for $\mu<0$ and $0$ for $\mu>0$, in agreement with Eq.~\eqref{eq:allgapsdrive}. For even $N$ the truncation preserves the sector structure, $e^{-\ii\mathsf T_x(\phi_mQ_{2M})}B_{2M}=\mathcal C_M[e^{-\ii\mathsf T_x(\phi_mQ_C)}B_2]$, so each edge state of the two-band operator gives one crossing in each lifted gap.

\subsection{Nearest-neighbor kagome drive}\label{sec:kagome}
\begin{figure}[t]
\centering
\import{figures/}{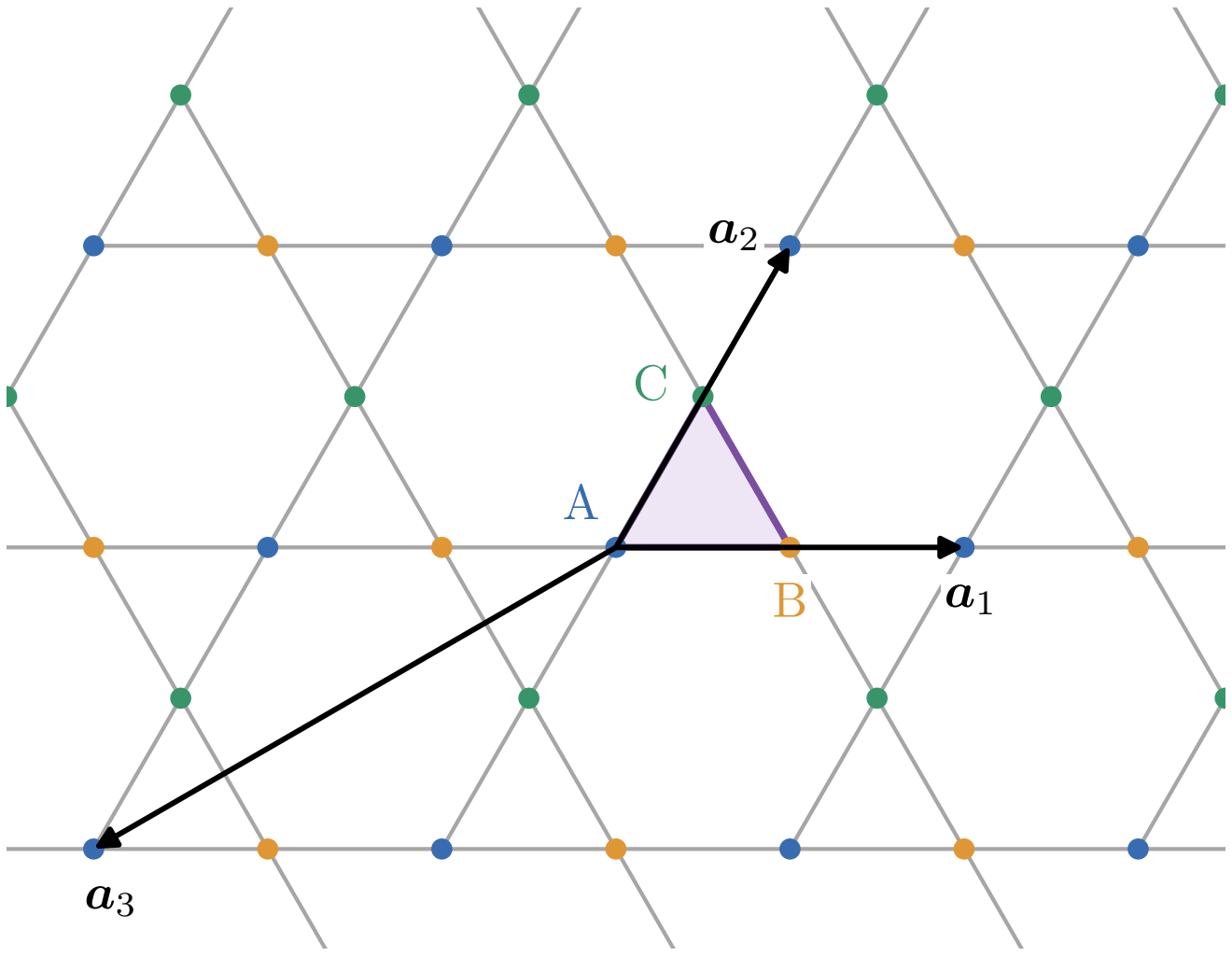}
\caption{\textbf{Kagome lattice.} Sublattices $A$, $B$, and $C$ (blue, orange, green) at $\bm R$, $\bm R+\bm a_1/2$, and $\bm R+\bm a_2/2$, with the unit cell at $\bm R=0$ shaded; its three bonds are the intracell triangle on which $H_\triangle$ and $J_\triangle$ act. The Bravais vectors satisfy $\bm a_1+\bm a_2+\bm a_3=0$, and the six exchanges of Eq.~\eqref{eq:kagomeswaps} translate sublattice $A$, $B$, and $C$ by $-\bm a_1$, $-\bm a_2$, and $-\bm a_3$, respectively.}
\label{fig:kagomelattice}
\end{figure}

We construct the three-band cyclic Floquet metal on the kagome lattice from pulses that are onsite or act on nearest neighbors, as in Eqs.~\eqref{eq:kagomeD} and \eqref{eq:mainkagome}. We \new{show in turn that eight pulses produce the parent (Sec.~\ref{sec:kagomeconstruction}), that it has exactly three simple cones and $\nu_{\rm SW}=1$ and that a ninth pulse gaps them into descendants with vanishing band Chern numbers (Sec.~\ref{sec:kagomecones}), and that an exact edge map fixes $W_g=+1$ for $\mu<0$ (Sec.~\ref{sec:kagomeedge}). We} take Bravais vectors $\bm a_1$, $\bm a_2$, and $\bm a_3=-\bm a_1-\bm a_2$, sites $\bm r_A=0$, $\bm r_B=\bm a_1/2$, and $\bm r_C=\bm a_2/2$ in the unit cell at $\bm R$ (Fig.~\ref{fig:kagomelattice}), Bloch states $\ket{X_{\bm k}}=\sum_{\bm R}e^{\ii\bm k\cdot\bm R}\ket{X_{\bm R}}$, and $k_j=\bm k\cdot\bm a_j$.

\subsubsection{Construction}\label{sec:kagomeconstruction}
The \new{parent is built from eight pulses, and the basic one} is a complete transfer between the two sites of a dimer, as in the Rudner--Lindner--Berg--Levin model~\cite{Rudner2013} and its cold-atom, photonic, and microwave \new{experiments}~\cite{Wintersperger2020,Mukherjee2017,Maczewsky2017,Hu2015}. On a dimer of sites $X$ and $Y$, the integrated Hamiltonian
\begin{equation}
 h_{XY}=\frac\pi2(\ket X-\ket Y)(\bra X-\bra Y),\qquad e^{-\ii h_{XY}}=S_{XY},
\end{equation}
exchanges the two sites without a phase; it contains onsite terms besides the hopping. Let $S_{XY}(\bm s)$ exchange $X_{\bm R}$ and $Y_{\bm R+\bm s}$ on all disjoint dimers. The six nearest-neighbor exchanges, in chronological order,
\begin{equation}
 S_{AB}(0),\quad S_{AC}(-\bm a_2),\quad S_{AB}(0),\quad S_{AB}(-\bm a_1),\quad S_{AB}(0),\quad S_{BC}(0),
 \label{eq:kagomeswaps}
\end{equation}
return each particle to its sublattice with a net translation, $A_{\bm R}\mapsto A_{\bm R-\bm a_1}$, $B_{\bm R}\mapsto B_{\bm R-\bm a_2}$, and $C_{\bm R}\mapsto C_{\bm R+\bm a_1+\bm a_2}$, as in the quantum walks of Ref.~\cite{GNVW2012}. Their product is
\begin{equation}
 D=\diag(z_1,z_2,z_3)=\diag(e^{\ii k_1},e^{\ii k_2},e^{-\ii(k_1+k_2)}),
\end{equation}
whose eigenvalues coincide pairwise along whole lines, such as $k_1=k_2$\new{, which two triangle pulses reduce to isolated cones}. The intracell triangle Hamiltonian $H_\triangle=\sum_{\bm R}\sum_{X\neq Y}\ket{X_{\bm R}}\bra{Y_{\bm R}}$ equals $3P-\id_3$ in the Bloch basis, with $P$ the projector onto $(1,1,1)/\sqrt3$, and $U_\triangle=e^{-\ii\pi H_\triangle/6}$ satisfies $e^{-\ii\pi/3}U_\triangle^2=R=\id_3-2P$, a real reflection that couples the three sublattices. The parent
\begin{equation}
 U_{\rm kag}=e^{-\ii\pi/3}U_\triangle DU_\triangle=GDG^T,\qquad G=e^{-\ii\pi/6}U_\triangle,
 \label{eq:kagomeparent}
\end{equation}
consists of eight pulses, each onsite or nearest neighbor. The scalar phase is a uniform onsite potential in one triangle pulse, which places the cones at the quasienergies $0,\mp2\pi/3$ of $U_{N=3}$.

\subsubsection{Cones, obstruction, and mass}\label{sec:kagomecones}
\new{We now show that $U_{\rm kag}$ has exactly three simple cones, one in each gap, that $\nu_{\rm SW}=1$, and that a ninth pulse gaps the cones into descendants with vanishing band Chern numbers.} The operator $U_{\rm kag}$ is symmetric, has determinant $-1$, and is similar to $DR$. An eigenvector $v$ of $DR$ with eigenvalue $\lambda$ obeys $(z_a-\lambda)v_a=\frac23z_a\sum_bv_b$, so every eigenspace is one dimensional unless $z_1=z_2=z_3$, which happens only at
\begin{equation}
 k_1=k_2=2\pi\ell/3,\qquad \ell=0,1,2 .
\end{equation}
There $D=z\id$ with $z^3=1$, the eigenvalues of $U_{\rm kag}$ are $(z,z,-z)$, and the doublets lie at $\varepsilon=0,-2\pi/3,2\pi/3$. In the real doublet basis $(1,-1,0)/\sqrt2$, $(1,1,-2)/\sqrt6$, the splitting is
\begin{equation}
 h_\ell=-\begin{pmatrix}(q_1+q_2)/2&(q_1-q_2)/(2\sqrt3)\\(q_1-q_2)/(2\sqrt3)&-(q_1+q_2)/2\end{pmatrix}+O(q^2),
\end{equation}
with eigenvalues $\pm\sqrt{(q_1^2+q_1q_2+q_2^2)/3}$, so each degeneracy is a simple cone.

\new{Since the triangle pulses enter $U_{\rm kag}=GDG^T$ only through the congruence by $G$, $\nu_{\rm SW}$ is fixed by the translations $D$ alone: by} Eq.~\eqref{eq:congruencebundle}, the real bundle of $GDG^T$ is that of $D$, the sum of three real lines with Takagi factors $e^{\ii k_1/2}$, $e^{\ii k_2/2}$, and $e^{-\ii(k_1+k_2)/2}$. Each changes sign around the cycle along which its translation phase winds, like a M\"obius band: around $k_1$, around $k_2$, and around both. With the generators $x,y\in H^1(T^2;\mathbb Z_2)$, $x^2=y^2=0$, the Whitney product formula~\cite{Nakahara2003,AhnReview2019} gives
\begin{equation}
 w_1=x+y+(x+y)=0,\qquad w_2=xy+x(x+y)+y(x+y)=xy,
\end{equation}
hence $\nu_{\rm SW}=1$. Since $U_{\rm kag}$ and $U_{N=3}$ both have determinant $-1$ and $\nu_{\rm SW}=1$, they are homotopic through symmetric unitaries after identifying $(k_1,k_2)$ with $(k_x,k_y)$ and the basis change of Sec.~\ref{sec:n3swapbasis} (Sec.~\ref{sec:classification}).

\new{To gap the cones we add a ninth pulse $e^{-\ii\mu J_\triangle}$, with $J_\triangle=-\ii(\Pi-\Pi^T)$ and the cyclic permutation $\Pi$ of the triangle sites ($\Pi_{13}=\Pi_{21}=\Pi_{32}=1$), which} commutes with $U_\triangle$ and acts as the mass $-\sqrt3\mu\sigma_y$ in the doublet basis. For $U_{\rm kag}(\mu)=e^{-\ii\mu J_\triangle}U_{\rm kag}$ and $\zeta^3=1$,
\begin{equation}
 \det(\zeta\id-U_{\rm kag}(\mu))=2\bigl[1-a\operatorname{Re}\bigl(\zeta^{-1}(z_1+z_2+z_3)\bigr)\bigr],\qquad a=\frac{2\cos\sqrt3\mu-1}{3},
\end{equation}
since $U_{\rm kag}(\mu)$ is similar to $DC_\mu$: the intracell operation $C_\mu=Re^{-\ii\mu J_\triangle}$ followed by the sublattice translations $D$. Both factors of $C_\mu$ are real and commute with $\Pi$, so $C_\mu$ is a real orthogonal matrix that is unchanged by a cyclic relabeling of the triangle sites, and its three diagonal entries are equal to $a$~\cite{HornJohnson2013}. The determinant is positive for $0<|\mu|\leq\mu_*=\pi/(3\sqrt3)$, where $0\leq a<1/3$, so all three reference gaps stay open on each signed interval. At the ends, $C_{\pm\mu_*}=-\Pi^{\pm1}$, and since $(D\Pi^{\pm1})^3=\id$ the three bands are flat, at the cube roots of $-1$, with smooth periodic eigenvectors; all Chern numbers therefore vanish on both intervals.

\new{The ninth pulse is needed because the two triangle pulses cannot supply the mass: unequal angles $b_{1,2}=\bar b\pm\eta$ only conjugate the operator with matched angles by the constant $e^{-\ii\eta H_\triangle}$ and leave all cones unchanged, while the mean angle $\bar b$ keeps the form $AMA^T$ and moves the cones, which merge with the third band into nodal lines at $\bar b=n\pi/3$; the construction therefore uses $\bar b=\pi/6$, midway between these values.}

\subsubsection{Edge map}\label{sec:kagomeedge}
\begin{figure*}[t]
\centering
\import{figures/}{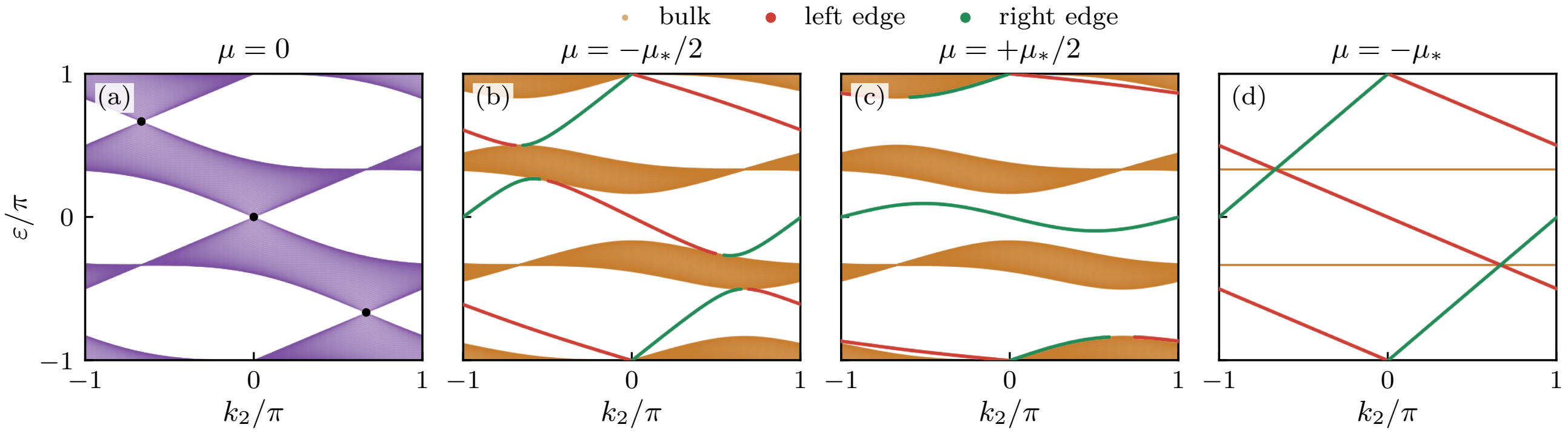}
\caption{\textbf{Quasienergy spectra of the kagome drive.} (a) Bulk spectrum of the cyclic Floquet metal $U_{\rm kag}$, projected along $k_1$; the black dots mark the three Dirac cones at $k_1=k_2=2\pi\ell/3$, with $\varepsilon=0,-2\pi/3,2\pi/3$. (b--d) Spectra of the half-space operator on a strip of $L=30$ cells open along $\bm a_1$, for $\mu=-\mu_*/2$ (anomalous), $\mu=+\mu_*/2$ (trivial), and $\mu=-\mu_*$ (flat bulk bands at $\varepsilon=\pi,\pm\pi/3$): bulk states (orange) and states with weight above $1/2$ in the three outermost cells of the left (red) or right (green) edge. In (b) and (d) one chiral mode per edge crosses every gap, with opposite chirality at the two edges; in (c) the edge states do not wind.}
\label{fig:kagomespectra}
\end{figure*}

\new{Since the bulk analysis leaves the absolute winding of the kagome descendants open, we fix it by following the edge exactly at the flat-band point $\mu=-\mu_*$, where a particle on the edge translates by one cell every two periods.} We open the lattice at $n=0$ in $\bm R=n\bm a_1+y\bm a_2$ and omit the whole generator $h_{XY}$ of every dimer that crosses the boundary; the upward triangles remain intact. This differs from the truncation of Sec.~\ref{sec:fredholm} only by the onsite term $(\pi/2)\ket X\bra X$ on the retained site, and an onsite boundary term leaves the edge index unchanged~\cite{Graf2018,Tauber2018}. Up to a constant onsite basis change, the left-edge subspace at $\mu=-\mu_*$ obeys
\begin{equation}
 B_{0,y}\mapsto-C_{0,y},\qquad C_{0,y}\mapsto-B_{0,y-1},\qquad
 U_\partial(k_2)=-\begin{pmatrix}0&e^{\ii k_2}\\1&0\end{pmatrix},
\end{equation}
so an edge particle advances by one cell every two periods, while the bulk trajectories close after three. The determinant $-e^{\ii k_2}$ gives a total quasienergy flow of $-1$ over the edge Brillouin zone, as for the boundary channel of Eq.~\eqref{eq:sm:channel}; no local one-dimensional Hamiltonian can generate such a translation~\cite{GNVW2012}. At $\mu=+\mu_*$ the boundary consists of finite closed orbits with zero net flow. \new{With the conventions of Sec.~\ref{sec:windings},} Eq.~\eqref{eq:sm:bulkedge} gives
\begin{equation}
 W_j^{\rm bulk}=\begin{cases}+1,&-\mu_*\leq\mu<0,\\0,&0<\mu\leq\mu_*,\end{cases}\qquad C_a=0,
 \label{eq:kagomeW}
\end{equation}
opposite in chirality to the two-pulse models for equally oriented momenta (Fig.~\ref{fig:kagomespectra}). \new{A direct integration of Eq.~\eqref{eq:bulkRudner} for the nine-pulse drive confirms these values (Table~\ref{tab:chambers}).}

\section{Quantized responses}\label{sec:responses}
To translate the winding jump into bulk responses that are measurable without an edge, we consider a family $U(s)$ through the cyclic Floquet metal $U(s=0)$ with gapped descendants on both sides that have vanishing band Chern numbers and satisfy the hypotheses of Sec.~\ref{sec:responsejump}. \new{We use the anomalous invariant $W_{\rm A}=-W_j^{\rm bulk}$ of Floquet--St\v{r}eda theory~\cite{PeraltaGavensky2025}, with the sign conventions of Sec.~\ref{sec:windings}.} The Floquet magnetization $\mathcal M_F$ is the change of the Floquet spectral density with a magnetic field, the analogue of the St\v{r}eda response of a Chern insulator~\cite{PeraltaGavensky2025},
\begin{equation}
 \mathcal M_F=-\int_{\rm zone}d\omega\,(\omega-\varepsilon_j)\,\frac{\partial\rho_F(\omega)}{\partial B}\bigg|_{B=0},
 \label{eq:FloquetStreda}
\end{equation}
with $\rho_F(\omega)$ the Floquet spectral density and the zone ending at a reference cut $\varepsilon_j$ in a bulk gap. The Chern--Simons axion coupling $\theta_{\rm CS}^F$ is defined in the synthetic dimension of the photon number of the drive, where $W_{\rm A}$ enters as a three-dimensional winding~\cite{PeraltaGavensky2026}. For a chosen Floquet zone,
\begin{equation}
 \mathcal M_F=-\frac{\hbar\Omega}{\Phi_0}W_{\rm A}=\frac{\hbar\Omega}{\Phi_0}W_j^{\rm bulk},\qquad
 \theta_{\rm CS}^F=2\pi W_{\rm A}=-2\pi W_j^{\rm bulk},
 \label{eq:response_literature}
\end{equation}
with $\Omega=2\pi/T$ and $\Phi_0=h/e$, so one magnetization quantum is $\hbar\Omega/\Phi_0=e/T$~\cite{PeraltaGavensky2025,PeraltaGavensky2026}. The lift $\theta_{\rm CS}^F$ is not reduced modulo $2\pi$, and it does not depend on the choice of zone, since shifting band $a$ by $n_a\Omega$ multiplies the periodized evolution by projector loops and changes the winding by $\sum_an_aC_a=0$ [Eq.~\eqref{eq:projectorwinding}]. \new{Unlike the magnetic moment of an occupied state, $\mathcal M_F$ is a spectral response: for} a finite sample with all states occupied and Peierls phases, the time-averaged moment $-T^{-1}\int_0^Tdt\,\partial_B\Tr H(B,t)$ vanishes identically, even in an anomalous phase.

With the same zone on both sides, Eq.~\eqref{eq:response_parity_general} gives
\begin{equation}
 \nu_{\rm SW}(U(s=0))=\frac{\Delta\theta_{\rm CS}^F}{2\pi}\bmod2=-\frac{\Phi_0}{\hbar\Omega}\Delta\mathcal M_F\bmod2 .
 \label{eq:response_parity_observable}
\end{equation}
The Stiefel--Whitney number of the parent is thus the parity of the number of $2\pi$ quanta in the jump of the axion angle and of magnetization quanta in the jump of $\mathcal M_F$ across the metal. In the two-pulse and kagome models the winding jumps by one, \new{so that from $\mu>0$ to $\mu<0$ the magnetization jumps by $-e/T$ and the axion angle by $+2\pi$ in the two-pulse models, and by $+e/T$ and $-2\pi$ in the kagome drive, with the conventions of Sec.~\ref{sec:windings}}.

\end{document}